\documentclass[trackchanges, twocolumn]{aastex7}

\usepackage{subcaption}

\newcommand\aastex{AAS\TeX}

\newcommand{\msun}{\mbox{M$_{\odot}$}}

\newcommand{\mgii}{\mbox{Mg\,{\sc ii}}}

\newcommand{\civ}{\mbox{C\,{\sc iv}}}

\newcommand{\nv}{\mbox{N\,{\sc v}}}

\newcommand{\siiv}{\mbox{Si\,{\sc iv}}}

\def\h2{$\rm H_2$}
\def\Nh2{$N$(H${_2}$)}

\def\lya{\ensuremath{{\rm Ly}\alpha}}

\def\kms{km\,s$^{-1}$}

\def\zem{$z_{\rm em}$}

\def\nh{$n_{\rm H}$}
\def\NH{$N_{\rm H}$}

\def\21{21-cm}

\def\t0{T$_{0}$}

\def\l{$\lambda$}

\def\c21{$C_{21}$}

\def\oiii{[O\,{\sc iii}]}

\def\nv{N~{\sc v}}
\def\civ{C~{\sc iv}}
\def\siiv{Si~{\sc iv}}

\def\aliii{Al~{\sc iii}}
\def\pv{P~{\sc v}}

\def\J13{J$1322+0524$}

\def\mbh{$M_{\rm BH}$}
\def\lbol{$L_{\rm bol}$}

\def\J13{J1322+0524}

\def\maxcol{log($N_H$) - log($U$)}
\def\logU{log $U$}
\def\a{log $a$}
\def\acont{log $a_{cont}$}
\def\aline{log $a_{line}$}
\def\SimBAL{{\tt SimBAL}}

\begin{document}

\title{Template \aastex v7 Article with Examples\footnote{Footnotes can be added to titles}}

%\title{ SimBAL analysis of broad absorption line variability in J132216.25+052446.3 \footnote{}}
\title{Two Decades of a Changing Wind: A Spectral-synthesis Analysis of Broad Absorption Line Variability in the Quasar J132216.25+052446.3}

\author[orcid=0009-0001-2178-4022,sname='Aromal',gname=Pathayappura]{Pathayappura Aromal}
%\altaffiliation{Physics and Astronomy department, University of Western Ontario, 1151 Richmond Street, London, N6A 3K7, Ontario, Canada}
\affiliation{Physics and Astronomy department, University of Western Ontario, 1151 Richmond Street, London, N6A 3K7, Ontario, Canada}
\affiliation{Institute for Earth and Space Exploration, University of Western Ontario, 1151 Richmond St., London, ON N6A 3K7, Canada}
\email[show]{apathaya@uwo.ca}  

\author[orcid=0009-0004-4787-1062,sname='Pumpo',gname=Chanuntorn]{Chanuntorn Pumpo}
\affiliation{Homer L. Dodge Department of Physics and Astronomy, The University of Oklahoma, 440 W. Brooks Street,
Norman, OK 73019, USA}
\email{} 

\author[orcid=0000-0001-6217-8101,sname='Gallagher',gname=Sarah]{Sarah C. Gallagher}
\affiliation{Physics and Astronomy department, University of Western Ontario, 1151 Richmond Street, London, N6A 3K7, Ontario, Canada}
\affiliation{Institute for Earth and Space Exploration, University of Western Ontario, 1151 Richmond St., London, ON N6A 3K7, Canada}
\email{sgalla4@uwo.ca} 

\author[orcid=0000-0002-3809-0051
,sname='Leighly',gname=Karen]{Karen M. Leighly}
\affiliation{Homer L. Dodge Department of Physics and Astronomy, The University of Oklahoma, 440 W. Brooks Street,
Norman, OK 73019, USA}
\email{} 

\author[orcid=0000-0002-3173-1098,sname='Choi',gname=Hyunseop]{Hyunseop Choi}
\affiliation{Department of Astronomy, University of Michigan, 323 West Hall, 1085 S. University Avenue, Ann Arbor, MI
48109, USA}
\email{} 

\author[orcid=0000-0002-0431-1645,sname='Terndrup',gname=Donald]{Donald M. Terndrup}
\affiliation{Homer L. Dodge Department of Physics and Astronomy, The University of Oklahoma, 440 W. Brooks Street,
Norman, OK 73019, USA}
\affiliation{Department of Astronomy, The Ohio State University, 140 W. 18th Ave., Columbus, OH 43210, USA}
\email{} 

\author[orcid=/0000-0002-9062-1921,sname='',gname=]{Raghunathan Srianand}
\affiliation{IUCAA, Postbag 4, Ganeshkind, Pune 411007, India}
\email{} 

\author[orcid=0000-0002-4912-9388, sname='',gname=]{Jens-Kristian Krogager}
\affiliation{French-Chilean Laboratory for Astronomy, IRL 3386, CNRS and U. de Chile, Casilla 36-D, Santiago, Chile}
\affiliation{Universit{\' e} Lyon 1, ENS de Lyon, CRAL, CNRS UMR 5574, Saint-Genis-Laval, France}
\email{} 

\author[orcid=0000-0002-4314-021X, sname='',gname=]{Manuela Bischetti}
\affiliation{Dipartimento di Fisica “Enrico Fermi,” Università di Pisa, Largo Bruno Pontecorvo 3, Pisa I-56127, Italy}
\email{} 

\author[orcid=0009-0009-2355-3795,sname='',gname=]{Gilberto Garcia}
\affiliation{Homer L. Dodge Department of Physics and Astronomy, The University of Oklahoma, 440 W. Brooks Street,
Norman, OK 73019, USA}
\email{}

\author[orcid=0009-0008-1950-3851
,sname='',gname=]{James Smith}
\affiliation{Physics and Astronomy department, University of Western Ontario, 1151 Richmond Street, London, N6A 3K7, Ontario, Canada}
\affiliation{Institute for Earth and Space Exploration, University of Western Ontario, 1151 Richmond St., London, ON N6A 3K7, Canada}
\email{} 

\author[orcid=0009-0003-4304-5575,sname='',gname=]{Nicolas Frisella}
\affiliation{Physics and Astronomy department, University of Western Ontario, 1151 Richmond Street, London, N6A 3K7, Ontario, Canada}
\affiliation{Institute for Earth and Space Exploration, University of Western Ontario, 1151 Richmond St., London, ON N6A 3K7, Canada}
\email{}

\begin{abstract}
We present a detailed multi-epoch spectral modeling study of short-timescale variability in broad absorption lines (BALs) in the high-redshift quasar SDSS J132216.25+052446.3 ($z_{\rm em}=2.0498$), spectroscopically monitored over $> 10$ epochs spanning more than two decades in the observer’s frame. The source exhibits three distinct \civ\ BAL components over a broad velocity range: BAL-A ($\sim$6000–10,000 km s$^{-1}$), BAL-B ($\sim$10,000–13,000 km s$^{-1}$), and BAL-C ($\sim$15,000–28,000 km s$^{-1}$). Using the forward-modeling spectral synthesis code \SimBAL, we reproduce the observed line-profiles and derive physical outflow parameters, including the ionization parameter ($\log U$), hydrogen column density ($N_{\rm H}$), and partial covering parameter ($\log a$) as functions of velocity. BAL-A and BAL-B exhibit multiple cycles of strengthening and weakening, primarily in \civ, \siiv, \nv, and \lya, driven by substantial changes in $N_{\rm H}$ and partial covering while $\log U$ remains nearly constant. In contrast, BAL-C shows more complex, non-uniform variability across its kinematic profile, with both $N_{\rm H}$ and partial covering increasing significantly at the highest velocities ($\geq 20,000$ \kms) before the BAL nearly disappears. Our analysis demonstrates (i) the importance of covering diagnostic transitions such as \siiv, \nv, and \pv, when present, which provide strong constraints on the \logU-\NH\ parameter space, and that (ii) the nature of BAL variability can help identify the varying outflow properties, which in this source indicate significant changes in both $N_{\rm H}$ and covering-fraction, with their relative amplitudes providing important clues to the physical mechanisms driving the variability. These results demonstrate the power of multi-epoch \SimBAL\ modeling to constrain the physical nature and long-term evolution of quasar outflows.
\end{abstract}


\section{Introduction}

Strong outflows from quasars manifest as broad absorption lines (BALs), characterized by widths of several thousand km s$^{-1}$ and velocities reaching up to several tens of thousands of km s$^{-1}$ relative to the systemic redshift ($z_{em}$) \citep{Weymann1991}.
Such outflows play a key role in galaxy formation and evolution as accretion-disk winds can regulate both black hole growth and star formation, contributing to the observed scaling relations between the two \citep{ostriker2010, kormendy2013}. 
AGN feedback is also required in cosmological simulations to quench star formation in massive galaxies and reproduce the observed galaxy population \citep{dave2019}.
Growing evidence suggests that BAL outflows may interact with the host-galaxy ISM and contribute to AGN feedback, supported by their inferred locations extending to tens-to-hundreds of parsecs, enhanced radio detection fractions, and tentative correlations with \oiii\ properties \citep{arav2018, choi2022a, petley2022, petley2024, temple2024}.

BAL outflows are present in $\sim$10-20\% of optically selected quasars and their outflow velocities can range from zero to a few 10,000 \kms\ with velocity widths reaching typically up to a few 1000 \kms\ \citep{hewett2003, Reichard2003, trump2006, gibson2009}.
BAL quasars observed by SDSS surveys from the early 2000s have led to a wealth of variability studies that have shown significant variability in high- and low-ionization BALs over a few months to years on rest-frame timescales \citep{Gibson2008, capellupo2011, Capellupo2012, filiz2012, Filiz2013, Vivek2014, mcgraw2017, yi2019b}. 
\citet{Filiz2013} found that 50-60 $\%$ of both \civ\ and \siiv\ BALs detectably vary on $\sim$1-4 yr rest-frame timescales with the strength of variability increasing with time. However, the variability shows no clear correlation with quasar properties \citep{aromal2023}.
On occasion, these include extreme variability events such as emergence, disappearance, and kinematic shifts in BAL profiles over a range of outflow velocities reaching up to a few 10,000 \kms\ \citep{mcgraw2017, rogerson2018, vivek2018, cicco2018, Aromal2021, wheatley2024, yi2024, vivek2026}. 
This extreme variability generally occurs at higher velocities.

Most BAL variability studies have relied primarily on serendipitous observations with non-uniform time sampling from large spectroscopic surveys (e.g., SDSS), whereas systematic monitoring of high-velocity BAL quasars with the Southern African Large Telescope (SALT), sampled at a regular, near-annual cadence, demonstrated clear variability trends across both short and long timescales \citep{aromal2023, Aromal2024}.
\citet{aromal2023} found that most high-velocity BAL outflows exhibit a characteristic rest-frame timescale of $\sim$6--7 years to evolve from a low-absorption state  to their peak absorption strength (i.e., from $\leq W_{\text{max}}/2$ to $W_{\text{max}}$ where $W_{\text{max}}$ stands for maximum equivalent width), and subsequently decay back to a weakened state ($\leq W_{\text{max}}/2$).
This likely reflects the underlying physical mechanisms operating on these timescales. Consequently, detailed spectral analysis is essential to understand which specific outflow properties vary over these characteristic periods to identify physical mechanisms driving the observed variability.

SDSS J132216.25+052446.3 ($r-$band = 18.50 mag), hereafter \J13, is a well-monitored source in the high velocity BAL sample which shows three distinct, strong BAL components and also large amplitude of variability in the 13 spectroscopic epochs over the last two decades.
In \citet{aromal2022}, we showed the extremely short-timescale variability of BAL components widely distributed across velocity space in \J13, including an emergence-disappearance cycle of a high-velocity BAL coordinated with a potentially line-locked, lower-velocity counterpart. We used equivalent width ratios among different ionic species, such as \civ, \siiv, \nv, and \lya, to derive lower limits on the ionization parameter (\logU); we hypothesized that the high-velocity feature represents a recently launched wind near the disk plane transiting across our line of sight, whereas the lower-velocity BAL located further away, responding to variations in the ionizing continuum.

Given the unique nature of the BAL variability observed in this well-monitored source, performing detailed spectral modeling represents a crucial next step. 
The spectral synthesis code \SimBAL\ \citep{leighly2018}, successfully applied to several BAL sub-classes, uses grids of ionic column densities from {\sc Cloudy} version c17.01 \citep{cloudy2017} and a Bayesian calibration method to forward-model BAL spectra and derive best-fitting parameters. % with uncertainties.
For the spectral energy distribution (SED) illuminating the slab of gas, a relatively soft SED is used that may be characteristic of quasar-luminosity (10$^{46}$ ergs$^{-1}$) objects \citep{hamann2013}.
We assume solar metallicities for the absorbing gas \citep{asplund2009}.
By fitting absorption lines from multiple ionization species, \SimBAL\ constrains several important outflow properties such as hydrogen column density ($N_{\mathrm{H}}$), covering fraction, and ionization parameter (U)  in the illuminated face of the outflow \citep{leighly2018, leighly2019, choi2020, choi2022b, green2023, bischetti2024, paola2025}. Combined with density estimates, these yield improved constraints on outflow distances—critical for understanding both the drivers of variability and the feedback impact on host galaxies.
Our previous work, \citet{aromal2022}, was based primarily on equivalent widths, whereas SimBAL provides a complementary framework for analyzing the outflow properties in individual velocity intervals, enabling a velocity-resolved study of the outflow.

Applying \SimBAL\ across all epochs will directly test whether variability arises from \logU, column density and/or covering-fraction changes.
Previous \SimBAL\ studies of individual sources have highlighted covering fraction changes as the primary driver of BAL variability \citep{green2023, paola2025}. This contrasts with many earlier works that invoked ionization parameter variations as the principal mechanism behind BAL variations based on qualitative observational arguments \citep[for example,][]{Capellupo2012, rogerson2018}.
\SimBAL\ can also quantify the degree of variation in each parameter in \J13, providing insight into the evolution of quasar outflows.
These objectives motivated the \SimBAL\ analysis of \J13\ presented in this work, providing the first multi-epoch spectral modeling study of short-timescale BAL variability across 12 spectroscopic epochs spanning an observer-frame baseline of more than two decades.

The paper is organized as follows. In section~\ref{sec:obs}, we present the details of the spectroscopic observations of \J13\ using SALT and data reduction methods. 
In section~\ref{sec:j1322_aromal2022}, we summarize the quasar and BAL properties of \J13\ presented in \citet{aromal2022}.
In section~\ref{sec:simbal_method}, we provide details of \SimBAL\ continuum and absorption-line modeling and the fitting methodology.
In section~\ref{sec:results}, we present our results based on \SimBAL\ analysis.
We summarize and discuss our main findings in section~\ref{sec:discussion}.
Throughout this paper we use the flat $\Lambda$CDM cosmology with  $H_0$ = 70 \kms\ Mpc$^{-1}$ and $\Omega_{m,0}$ = 0.3.

\section{Observations $\&$  Data used in this study}
\label{sec:obs}

\begin{table*}
    \centering
    \caption{Log of observations and details of spectra obtained at different epochs}
    \begin{tabular}{ccccccc}
    \hline
    Epoch & Telescope & \multicolumn{2}{c}{Date of observations} & Exposure  & Spectral  & S/N$^{a}$   \\ 
    &       used  & (M/D/Y) & (MJD) &  time (s)& res. (\kms) &  \\
    \hline\hline
      1& SDSS & 04-12-2002 & 52376  & 7207 & 150 & 13.37  \\
      2& SDSS & 03-13-2011 & 55633  & 7207 & 150 & 26.41 \\
      3& SDSS & 05-22-2011 & 55703  & 7207 & 150 & 26.08 \\
      4& SALT & 06-21-2015 & 57194 & 2400 & 304 & 29.37 \\
      5& SALT & 04-15-2016 & 57493  & 2400 & 304 & 22.80  \\
      6& SALT & 05-07-2018 & 58245  & 2074 & 304 & 15.62 \\
      7& SALT & 06-09-2019 & 58643  & 2400 & 304 & 19.89 \\    
      8& SALT & 03-23-2020 & 58931  & 2400 & 304 & 35.55 \\    
      9 & SALT & 02-17-2021 & 59262  & 2500 & 304 & 42.46 \\    
      10& SALT & 05-10-2021 & 59344  & 2500 & 304 & 54.69 \\    
      11& SALT & 06-02-2022 & 59732  & 2350 & 304 & 47.48 \\ 
      12& SALT & 03-08-2024 & 60377 & 2400 & 304 & 25.54 \\ 
      13& SALT & 06-17-2025 & 60843  & 2500 & 304 & 20.60 \\ 
      \hline
     \end{tabular}
     \smallskip
     \begin{minipage}{\linewidth}
     \footnotesize
     \centering
     $^{a}$ Signal-to-noise ratio per pixel calculated over the wavelength range 4900--5200 \text{\AA}.
     \end{minipage}
\label{tab_obs}
\end{table*}

Spectra of \J13 were obtained over three epochs as part of the SDSS/BOSS (Sloan Digital Sky Survey/Baryon Oscillation Spectroscopic Survey). Since 2015, we have conducted spectroscopic monitoring of \J13 with the Southern African Large Telescope (SALT; \citealt{buckley2005}), spanning more than a decade. Details of the 13 spectra available for this source are provided in Table~\ref{tab_obs}.
Note that we exclude the epoch 1 SDSS spectrum (MJD 52376) from our \SimBAL\ analysis because its spectral coverage extends only down to $\sim 1250$ \AA, omitting several key diagnostic transitions, including \nv, \lya, and \pv, that are present in the remaining spectra.
The first seven SALT spectra, spanning from MJD 57194 (2015) to MJD 59344 (2021), were presented in our previous study of this source \citep{aromal2022}. Subsequently, we monitored this object for an additional three epochs—specifically at MJDs 59732, 60377, and 60843—that are presented for the first time in this work.
We used the Robert Stobie Spectrograph \citep{Burgh2003,Kobulnicky2003} at SALT in the long-slit mode using a 1.5" wide slit and the PG0900 grating. 
%(kept at a position angle, PA = 0.0 for epochs 4, 5 and  7, PA = 85.0 for epoch 6 and PA = 80.0 for epochs 8, 9, 10, 11, 12 and 13).  
With GR angle=$12.5^{\circ}$ and CAM angle=$25.0^{\circ}$, this setting provides a wavelength coverage of $3210-6300$ {\AA} excluding the 4216-4273 {\AA} and 5276-5331 {\AA} regions falling in the CCD gaps. 

The raw CCD frames were initially processed using the SALT data reduction pipeline \citep{Crawford2010}. Subsequent reduction of the resulting 2D spectra was carried out using standard {\sc iraf}\footnote{NOIRLab IRAF is distributed by the Community Science and Data Center at NSF NOIRLab, which is managed by the Association of Universities for Research in Astronomy (AURA) under a cooperative agreement with the U.S. National Science Foundation.} routines. 
All science frames were corrected for flat-field variations and cleaned for cosmic rays. One-dimensional quasar spectra for each epoch were extracted from the background-subtracted 2D fames using the {\sc iraf} task ``apall". Wavelength calibration was performed using standard Argon arc lamp spectra.
To further improve the wavelength accuracy, prominent skylines in the calibrated spectra were compared with the SALT skyline atlas, and additional corrections were applied when necessary. Flux calibration was carried out using the standard stars G93-48 and LTT4364 observed close in time to the science observations.

Our SALT spectra typically have a spectral resolution of $R \sim 830$ (roughly a factor of two smaller than that of SDSS) at central wavelength $4780$ \AA\ and S/N in the range 13-55  per-pixel. In total, we have spectra of \J13 obtained during 13 epochs spreading over 24 years ($\sim$ 8 years in the rest frame). We denote them by epoch-1, epoch-2, etc., in chronological order (given in column 1 of Table~\ref{tab_obs}).
In the SDSS catalog \citep{paris2012}, the quoted emission redshift of \J13 is \zem = $2.0574 \pm 0.0002$. \citet{Hewett2010} derive a systemic redshift of \zem = $2.0498 \pm 0.0006$ from the fit of the C~{\sc iii}] emission. We use the latter value as the systemic redshift for all the discussions in this paper.

\section{Quasar and BAL properties of \J13}
\label{sec:j1322_aromal2022}

In this section, we briefly summarize the quasar and BAL properties of \J13\ as discussed in \citet{aromal2022}. 
%From single-epoch virial black hole mass (\mbh) using \civ\ emission line \citep{vestergaard}, we calculated that \J13\ has \mbh\ = $10^{9.75}$ \msun ($\pm 0.6$ dex). 
Using the \citet{coatman2017} estimator that takes \civ\ emission-line blueshifts into account, we calculate a black-hole mass of \mbh\ = $10^{9.26}$ \msun\ ($\pm 0.2$ dex).
The bolometric luminosity calculated from bolometric corrections using the flux at 1350 \AA\ is log(\lbol, erg s$^{-1}$) = 47.01 \citep{richards2006} which then gives an Eddington ratio, $r_{\rm Edd}$ = 0.45, in the sub-Eddington regime.

For BALs in \J13, motivated by the three distinct, visible absorption features observed throughout the monitoring period, we divided the full BAL profile into three components: BAL-A (6000–10,000~\kms), BAL-B (10,000–13,000~\kms), and BAL-C (15,000–28,000~\kms).
BAL-A and BAL-B are already present in the first SDSS epoch (MJD 52376) and exhibit dramatic variability over the subsequent 12 epochs. In BAL-A, in addition to \civ, we also detect strong \nv, \lya, and also \siiv\ absorption whenever the \civ\ and \nv\ equivalent widths are sufficiently large. These transitions vary in unison, showing two cycles of weakening and strengthening, although with different amplitudes.
BAL-B exhibits variability trends similar to those of BAL-A, albeit with weaker absorption strength and without detectable \siiv\ absorption in any epoch. 
In contrast, BAL-C, a very high-velocity absorption feature with a velocity width exceeding $10,000$ \kms, gradually emerges starting in epoch 4, reaches its maximum absorption strength by epoch 7, and subsequently weakens through epoch 10.

We carried out a detailed equivalent-width based analysis in \citet{aromal2022}, where we demonstrated correlated variability between different BAL components and also between absorption from different ionic species within the same BAL. 
Using the equivalent width ratios of different ions together with {\sc Cloudy} simulations \citep{cloudy2017}, we placed a rough lower limit on \logU, i.e., \logU\ $\geq 0$.
We subsequently argued that the absorbing gas associated with BAL-A is situated at a distance of $\leq 113\text{ pc}$, assuming a realistic cloud density and geometry, while remaining outside of the broad-line region ($\geq 0.1\text{ pc}$) based on the observed absorption of BLR emission.
For BAL-C, such an analysis was more difficult because of the blended nature of the \nv\ and \lya\ absorption, as well as the absence of strong \siiv\ absorption. Nevertheless, the emergence of BAL-C over a broad velocity range may indicate the presence of newly launched gas originating close to the accretion disk, crossing our line of sight before quickly transiting out of view due to its extreme velocity and proximity to the central engine.

\begin{figure*}
    \centering
    \includegraphics[viewport=5 5 950 1180, width=0.75\textwidth,clip=true]{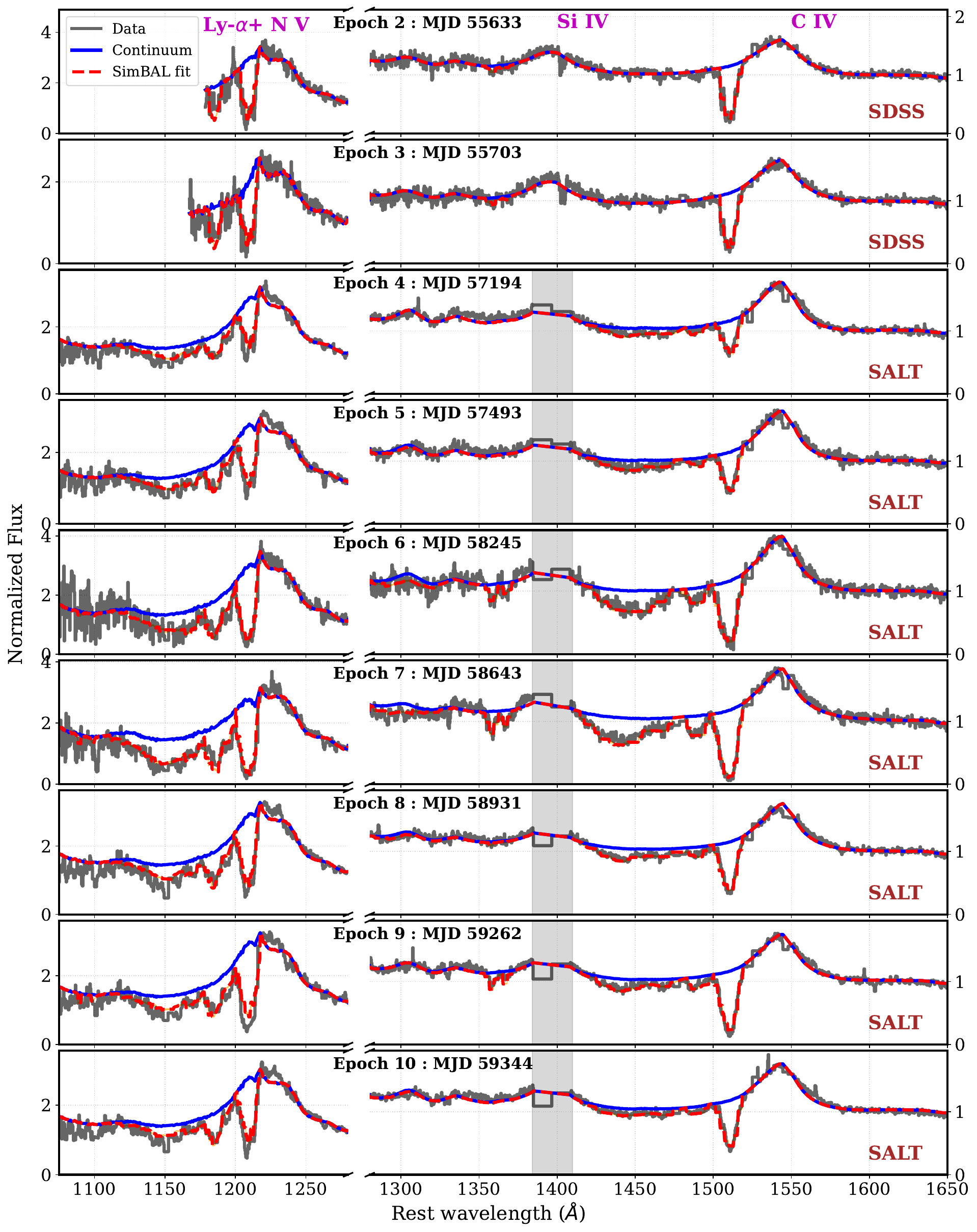}
    \caption{The final \SimBAL\ fits (red) of \J13\ (\zem=2.0498) for all the considered spectroscopic epochs (black), i.e., epochs 2 to 13. The \SimBAL\ continuum fits also shown (blue) with the gray shaded region representing the CCD gaps in SALT spectra. For ease of comparison, all spectra are normalized relative to the average flux in the $1630$--$1650$~\AA\ wavelength interval. Note that we exclude the epoch-1 SDSS (MJD 52376) spectrum from \SimBAL\ modelling as it lacks blue coverage ($< 1250$ \AA) of the \nv\ and \lya\ BALs crucial for our analysis.}
    \label{fig:simbal_fits}
\end{figure*}

\begin{figure*}
    \centering
    \includegraphics[viewport=5 0 950 425, width=0.75\textwidth,clip=true]{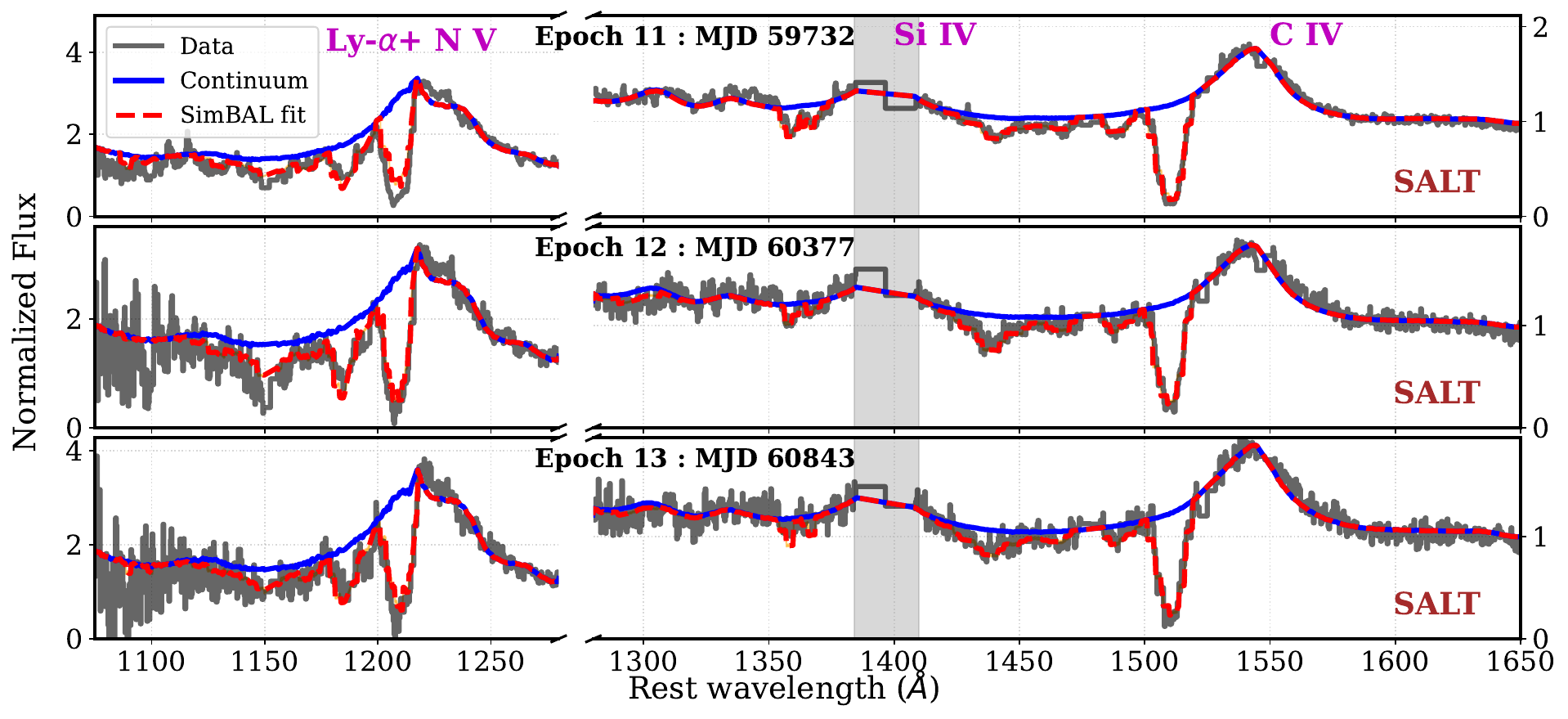}
    \caption{Figure 1 (continued).}
    \label{fig:simbal_fits_contd}
\end{figure*}

{\it The conclusions from our previous analysis were primarily based on qualitative observational arguments and equivalent-width ratios, where much of the kinematic information is lost. Through \SimBAL\ modeling, we aim to investigate the physical properties of the BAL outflows as a function of velocity and to better understand the origin of the BAL variability by examining how these properties evolve with time.}

\section{SimBAL analysis}
\label{sec:simbal_method}

We utilize the state-of-the-art, novel spectral synthesis code \SimBAL, which employs forward modeling to fit the spectra of BAL quasars using Markov chain Monte Carlo (MCMC) methods \citep{leighly2018}. In its initial development, \SimBAL\ was primarily used to model absorption lines alone \citep{leighly2018}. However, following \citet{choi2020}, the current version of the code performs simultaneous modeling of the continuum, emission lines (the pseudo-continuum), and absorption components. 
We describe our spectral-fitting methodology in detail in the following subsections.

\subsection{Continuum and emission line fits}

For the continuum, \SimBAL\ utilizes a conventional power-law model characterized by a normalization constant and a spectral index (slope) parameter. To model the emission lines, following \citet{choi2022b}, \SimBAL\ implements a spectral principal component analysis (SPCA) approach. This method utilizes two distinct sets of eigenvectors: the first set which is used from 1020--1285 \AA, while the second spans from 1285--2000 \AA. The first set comprises five parameters, including four coefficient parameters that fix the line ratios of the emission lines and one amplitude parameter. Similarly, the second set consists of three coefficient parameters and one amplitude parameter. We refer the reader to Pumpo et al. (in prep), \citet{choi2022a} and \citet{paola2025} for a detailed explanation regarding this pseudo-continuum modeling framework.

One of the primary challenges in modeling high-z BAL sources arises from intervening absorption, particularly from the \lya\ forest absorption from the intergalactic medium blueward of \lya\ emission line. 
To mitigate its impact on our \SimBAL\ fits, we apply an iterative $\sigma$-clipping procedure across the entire spectrum, following the methodology described in \citet{paola2025}. We subsequently perform a  visual inspection to verify that potential BAL features are not inadvertently masked by this process.

\subsection{Absorption line modeling}

The absorption-line modeling is performed using six parameters that are critical for characterizing BAL outflows. These parameters include: (i) the maximum velocity of the outflow ($v_{\text{max}}$), (ii) the width of each velocity bin, (iii) the gas density, (iv) the ionization parameter ($\log U$), (v) the combination column density parameter, \maxcol, and (vi) the covering-fraction parameter, \a. 
Each of these parameters is briefly explained below; we refer the reader to  \citet{leighly2018, leighly2019} for a more comprehensive discussion.

Specifying $v_{\text{max}}$ and the velocity width of the bins defines the total velocity range over which the absorption-line modeling is conducted. For this purpose, we implement a top-hat accordion model opacity, wherein a given BAL component is divided into equally spaced velocity bins to allow different parts of the BAL profile to be modeled independently. As noted previously, this approach preserves kinematic information by mapping the absorption parameters as a function of outflow velocity.

The combination parameter \maxcol\ represents the column density of the absorber measured relative to the hydrogen ionization front that is dependent on the shape of the incident SED. Furthermore, instead of `step function' treatment of partial covering, \SimBAL\ uses a partial covering parameter `$a$' (often fitted logarithmically as \a) that models an inhomogeneous partial covering of the continuum and emission lines through a power law opacity profile of the BAL absorber \citep{dekool2002, arav2005, leighly2019}. 
Optionally, the covering-fraction parameter can be decoupled for the continuum and the broad-line region (BLR) emission (in that case, \acont\ and \aline\ respectively); this differential partial covering scenario can account for the relative covering fraction of the BAL absorber with respect to the continuum and BLR region separately.
This is justified as the continuum and BLR are in physically distinct regions.
In this parameterization, \a\ exhibits an inverse relationship with the effective covering fraction. Specifically, a small value of \a\ indicates that the gas maintains a relatively high opacity over a large fraction of the emission region. Conversely, a large value of \a\ corresponds to a lower overall covering fraction, where the gas provides low opacity across most of the emission source and achieves high opacity over only a small spatial fraction \citep[See Figures 12 and 13 in][]{leighly2019}.

\begin{figure}
    \centering
    \includegraphics[viewport=10 20 1570 720, width=\textwidth,clip=true]{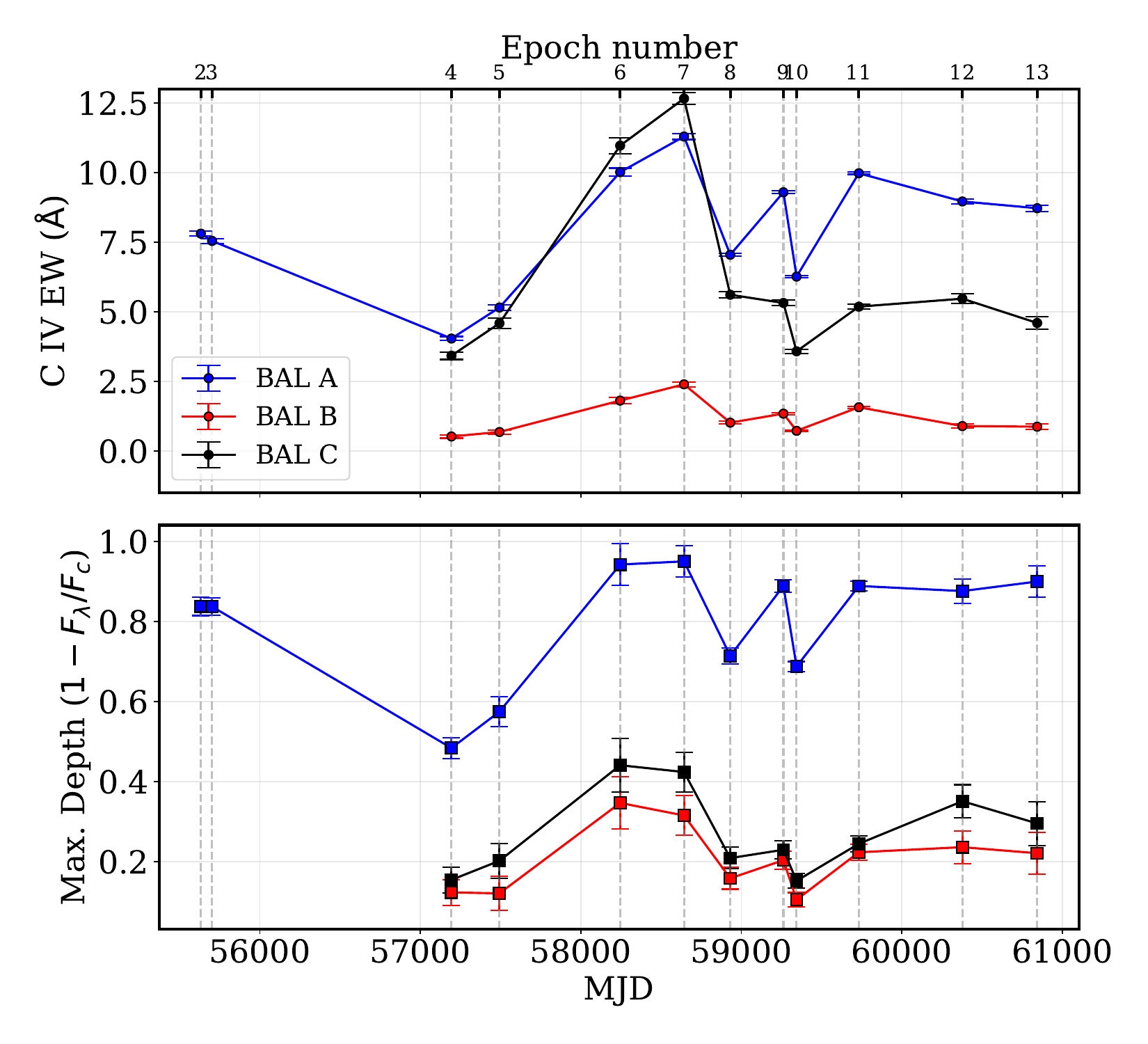}
    \caption{This figure shows \civ\ equivalent widths (top panel) and maximum absorption depth, i.e $1 - F_\lambda/F_c$ where $F_\lambda$ and $F_c$ are observed and continuum flux respectively, (calculated using the \SimBAL\ continuum fits) as a function of time for all the spectroscopic epochs considered in this study. All three BAL components exhibit broadly coordinated variability during our monitoring.}
    \label{fig:simbal_civ_EW}
\end{figure}

\begin{figure*}
    \centering
    \includegraphics[viewport=20 10 1750 845, width=0.9\textwidth,clip=true]{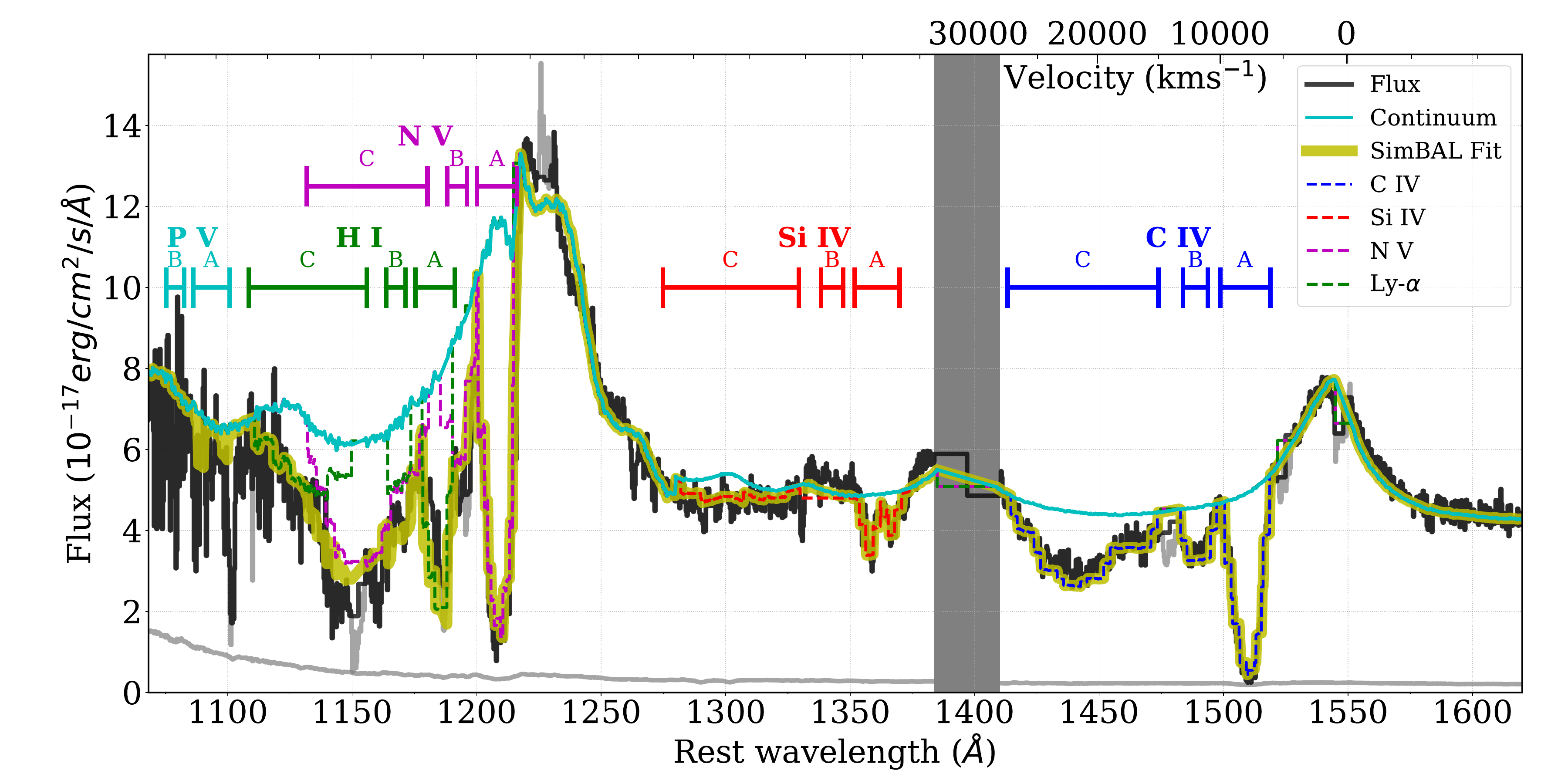}
    \caption{The \SimBAL\ fit to epoch-7 spectrum (MJD 58643) with BALs from different transitions marked in different colors. The individual contributions to the absorption from different transitions (including \civ, \siiv, \nv, \lya\ and \pv) of each BAL component is also shown separately in the figure. The gray points represent the data point removed after our 3-$\sigma$ clipping method and ignored during \SimBAL\ fitting. The top y-axis also shows the \civ\ outflow velocity for the BAL region considered. The error spectrum is shown as a gray solid curve at the bottom of the figure.
    }
    \label{fig:ep7_simbal_fit}
\end{figure*}

\subsection{SimBAL fitting method}

In the following paragraphs, we detail the choices made while fitting the absorption parameters in our analysis.
For BAL A, B and C, we fixed the number of velocity bins ($n_{bin}$) as 5, 2, and 6 per BAL, respectively.
Note that \citet{leighly2018} showed that the \SimBAL\ results are independent of the number of bins as long as it is neither too large nor too small.
Given the maximum BAL velocities (as mentioned in section~\ref{sec:j1322_aromal2022}) and $n_{bin}$ values, the typical velocity widths of a bin are $\sim$500, $\sim$1,000 and $\sim$2,000 \kms\ for BAL A, B and C respectively.
As there are no density sensitive lines in the observed wavelength region, we set it to be $n_H = 10^6$ cm$^{-3}$ for each component. 
This choice is motivated by similar BAL and molecular outflow densities estimated using density-sensitive lines in previous studies in the literature \citep{arav2018,choi2022b,green2023, balashev2025}.

The remaining three key parameters are \logU, \maxcol, and \a. To account for the differential covering fractions of the continuum and emission-line regions, particularly in BAL-A, we use two separate covering-fraction parameters, \acont\ and \aline, instead of a single covering-fraction parameter.
However, for BAL-B and BAL-C, we use only \acont\ as they do not overlap with any emission lines in the velocity space.
We adopt a single \logU\ value for each BAL component, i.e., independent \logU\ values for BAL-A, BAL-B, and BAL-C under the assumption that \logU\ remains constant across the velocity range of an individual BAL component \citep{choi2022a, bischetti2024, paola2025}. However, within each individual velocity bin, the parameters \maxcol, \acont, and \aline\ are allowed to vary freely during the optimization.

We run \SimBAL\ until the MCMC chains are converged and use these best-fitting models to extract best-fit outflow parameters with uncertainties from the posterior distributions.
Our approach differs slightly from previous \SimBAL\ variability studies such as \citet{green2023} and \citet{paola2025}. In these studies, only one of the absorption parameters from \logU, \maxcol, \ and \a\ was allowed to vary between epochs, while the others were kept fixed. 
The primary driver of variability was then identified by evaluating and comparing the quality of the resulting \SimBAL\ fits.
In contrast, our analysis allows all absorption parameters to vary between epochs without imposing any additional constraints. 
After the spectra from different epochs are modeled, we recover the best-fit parameters for each epoch and investigate their temporal evolution to better understand the physical drivers of the BAL variability. 
%Note that absorption from \civ, \siiv, \nv\ and \lya\ are mainly used to model each component while also making use of the coverage of other lines such as \pv\ and low-ionization \aliii\ absorption.

\section{Results}
\label{sec:results}

We carried out independent \SimBAL\ modeling for 12 spectroscopic epochs of \J13\ with the continuum, emission-line, and absorption-line parameters described in Section~\ref{sec:simbal_method}. 
The computationally intensive \SimBAL\ runs were performed using shared high-performance computing (HPC) clusters.
Because our aim is to obtain tight constraints on outflow parameters using as many diagnostic transitions as possible, it is crucial to include \nv, \lya, and other higher energy UV transitions  in \SimBAL\ modeling. Because these features fall outside the spectral coverage of the epoch 1 SDSS spectrum at MJD 52376, which only extends to $\sim$1250\AA, we excluded epoch-1 from our analysis.
The resulting \SimBAL\ fits for the remaining epochs, along with the observed spectra and corresponding continuum models, are shown in Figures~\ref{fig:simbal_fits} \& \ref{fig:simbal_fits_contd}. 
%All spectroscopic epochs are well reproduced by the SimBAL fits within acceptable uncertainties. 
Figure~\ref{fig:simbal_civ_EW} shows the \civ\ equivalent widths and maximum absorption depth (estimated using the \SimBAL\ continuum models) as a function of time for all BAL components. As evident in this figure, the BALs vary significantly across the observed epochs; in particular, BAL-A exhibits multiple cycles of strengthening and weakening.

In Figure~\ref{fig:ep7_simbal_fit}, we show the individual absorption profiles from each ionic species contributing to the total absorption modeled by \SimBAL\ for epoch 7, where the absorption is the strongest among all epochs. This figure demonstrates the substantial overlap between \nv\ and \lya\ for the different components, particularly BAL-B and BAL-C. The prominent \nv\ absorption relative to \civ, \siiv, and \lya\ for each component clearly indicates a highly ionized outflow across the BAL velocity range. 
Notably, the \SimBAL\ model also shows weak \pv\ absorption for BAL-A on the blue side near $1100$ \AA\ within a wavelength region covered by all SALT epochs. 
The presence of \pv\ is consistent with the observed flux in that region, despite the absence of a distinct, well-defined absorption feature due to low signal-to-noise ratio (S/N) and contamination from the \lya\ forest.
This weak component becomes particularly apparent when the \civ\ absorption is strong, as observed during epoch-7.
In the following subsections, we look at the nature of best-fit outflow parameters extracted from \SimBAL\ models and how they vary between spectroscopic epochs 2 to 13 (years 2011-2025).

\subsection{Outflow parameters and their time dependence}

\begin{figure*}
    \centering
    \includegraphics[viewport=10 20 1300 850, width=0.9\textwidth,clip=true]{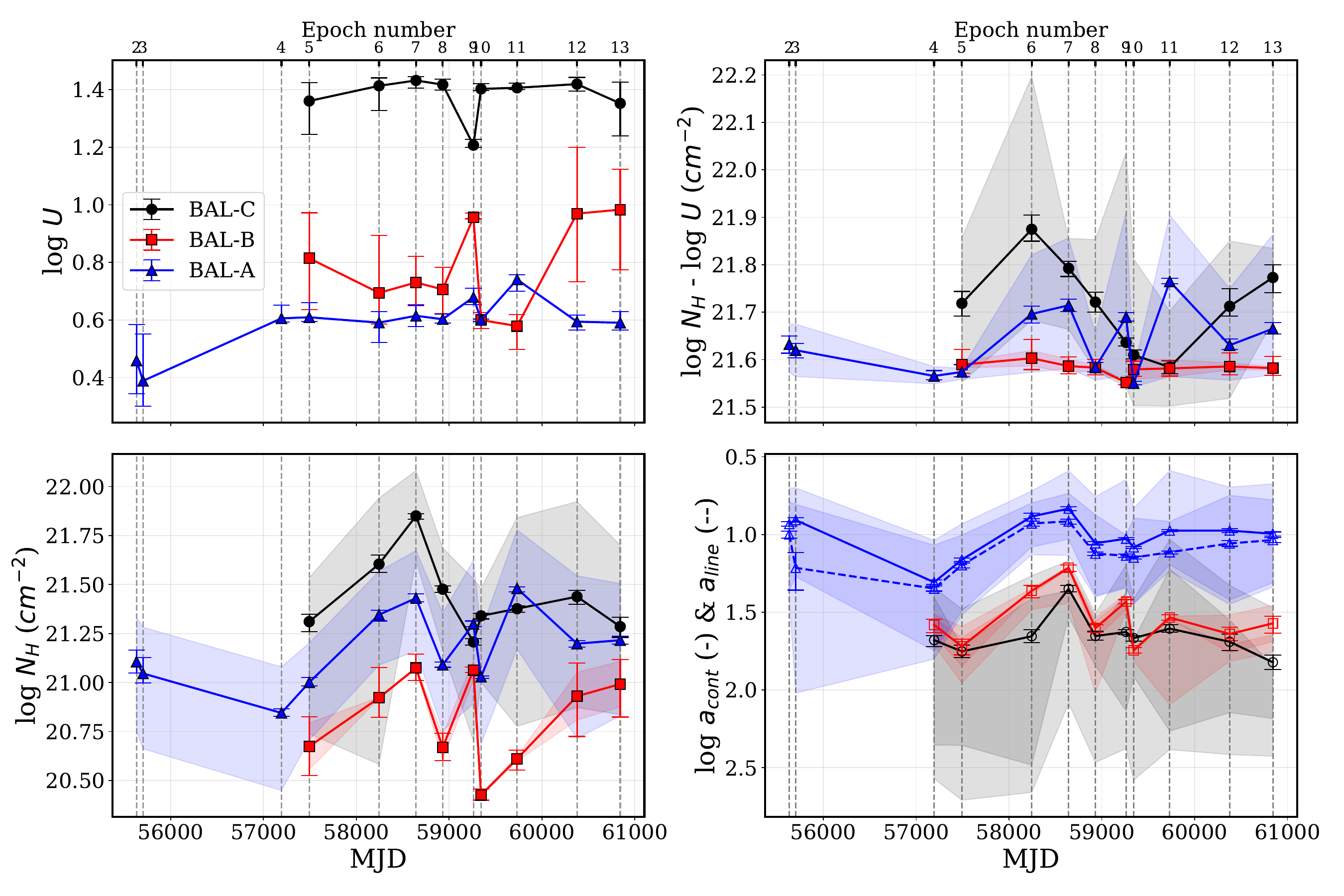}
    \caption{The best-fit outflow parameters --- \logU\ (top left), \maxcol\ (top right), \NH\ (bottom left) and \acont\ \& \aline\ (bottom right) --- varying as a function of time after averaging over all the bins for BAL-A (low- velocity BAL), BAL-B and BAL-C (highest velocity BAL). Error bars represent the $1\sigma$ uncertainties extracted from the posterior probability distributions of each bin when computing the mean. The shaded region shows the spread between the minimum and maximum value of each parameter among all the velocity bins in a BAL.
    There are substantial variations in both \NH\ and \a\ across all BAL components, albeit with different relative contributions, while \logU\ remains approximately constant.
    }
    \label{fig:simbal_param_vs_mjd}
\end{figure*}

Using \SimBAL\ models for the observed spectra from epoch 2 to epoch 13 (spanning $\sim$5 years in the rest-frame), we extract the best-fit outflow parameters for each epoch. In Figure~\ref{fig:simbal_param_vs_mjd}, we show how key outflow properties such as \logU, \maxcol, \acont, and \aline\ vary as a function of time. These values are averaged over all the velocity bins within a given BAL component. While BAL-A is present across all epochs, this is not the case for BAL-B and BAL-C. For these latter components, absorption is very weak until epoch-6, becomes relatively strong in epochs 6 and 7, and subsequently weakens during the remaining epochs. Consequently, the best-fit parameters for BAL-B and BAL-C in all epochs, except epoch-6 and 7, should be treated with caution. Furthermore, unlike BAL-A and BAL-B, the \pv\ BAL region is not covered for BAL-C in any of the observed epochs.

Figure~\ref{fig:simbal_param_vs_mjd} demonstrates that \logU\ for any BAL component remains roughly constant and does not vary by more than $0.25\text{ dex}$ across all epochs. Both BAL-A and BAL-B show a consistent ionization parameter of \logU\ $\sim 0.6$ and $\sim 0.8$ respectively, whereas BAL-C exhibits a much higher value near \logU\ $\sim 1.4$. As noted previously, this indicates the highly ionized nature of all BAL outflows, with \logU\ values well above zero. 
We calculate the total column density by summing the covering fraction-weighted column densities from each top-hat bin using the relation: $\log(\text{\NH}_{,\text{corrected}}) = (\log(\text{\NH})-\logU) + \logU - \log(1+10^{\log a})$ \citep{arav2005, leighly2018, choi2022a}. The resulting average \NH$_{,\text{corrected}}$ values span $21\text{--}21.5\text{ cm}^{-2}$, $20.5\text{--}21\text{ cm}^{-2}$, and $21.1\text{--}21.8\text{ cm}^{-2}$ across all epochs for BAL-A, BAL-B, and BAL-C, respectively. The large changes in \NH\ values for each BAL are expected to contribute to the BAL variability in \J13, as discussed in Section~\ref{sec:discussion}.

Furthermore, Fig~\ref{fig:simbal_param_vs_mjd} indicates that alongside variations in \NH, the covering fraction parameter \a\ plays a critical role in driving the large changes in absorption strength.
Both \acont\ and \aline\ show substantial changes across epochs with \acont\ spanning ranges of $0.8\text{--}1.3$, $1.2\text{--}1.7$, and $1.6\text{--}2$ for BAL-A, BAL-B, and BAL-C, respectively.
These parameters reach their lowest values (corresponding to a larger covering fraction) in epochs 6 and 7, where the overall absorption is strongest across all components. Interestingly, the \acont\ and \aline\ values are nearly identical for BAL-A, indicating that the absorber is located beyond the broad-line region (BLR) as it exhibits similar covering fractions for both the continuum and line emission. 
Note that the \aline\ parameter is neglected for BAL-B and BAL-C, as they are well-separated from any strong emission lines in velocity space.
A comparison of the time evolution of \a\ and \NH\ values (Figure~\ref{fig:simbal_param_vs_mjd}) with the \civ\ EW variations (Figure~\ref{fig:simbal_civ_EW}) clearly illustrates how closely they track one another.
The best-fit parameter values for each BAL component are presented in Table~\ref{tab:simbal_params}.
To illustrate how the observed ranges in \NH\ and \a\ physically translate into changes in the absorption profiles, we present a detailed analysis in Section~\ref{subsec:reasons_bal_variability}.

\begin{table*}
    \centering
    \caption{\SimBAL\ best-fit parameters}
    \label{tab:simbal_params}
    \begin{tabular}{lcccccccc}
        \hline
        BAL &
        Epoch &
        $v_{max}^{a}$ &
        $\Delta v_{bin}^{a}$ &
        $\log U^{a}$ &
        $\log N_{\mathrm{H}} - \log U^{b}$ &
        $\log a_{cont}^{c}$ &
        $\log a_{line}^{c}$ &
        $\log N_{H, corrected}^{d}$ \\
        &  & (\kms) & (\kms) &  & (cm$^{-2}$) & & & (cm$^{-2}$)  \\
        \hline
        A & 2 & 8337$_{-6}^{+3}$ & 443$_{-1}^{+2}$ & 0.45$_{-0.11}^{+0.12}$ & 21.57-21.67 (21.63) & 0.79--1.41 (0.93) & 0.79--1.41 (0.99) & 20.75-21.33 (21.10)
         \\
        & 3 & 8392$_{-1}^{+1}$ & 444$_{-1}^{+1}$ & 0.39$_{-0.09}^{+0.16}$ & 21.56-21.67 (21.62) & 0.80--2.02 (0.90) & 0.80--2.02 (1.21) & 20.66-21.28 (21.04)
         \\
         & 4 & 8915$_{-7}^{+18}$ & 576$_{-2}^{+1}$ & 0.60$_{-0.01}^{+0.05}$ & 21.54-21.58 (21.56) & 1.06--1.80 (1.30) & 1.07--1.80 (1.35) & 20.44-21.08 (20.84)
         \\ 
         & 5 & 8843$_{-11}^{+8}$ & 563$_{-1}^{+2}$ & 0.61$_{-0.02}^{+0.05}$ & 21.55-21.58 (21.57) & 1.00--1.51 (1.16) & 1.00--1.51 (1.19) & 20.70-21.20 (21.00)
         \\
         & 6 & 9031$_{-3}^{+3}$ & 605$_{-1}^{+1}$ & 0.59$_{-0.07}^{+0.04}$ & 21.57-21.82 (21.69) & 0.79--1.13 (0.88) & 0.79--1.13 (0.93) & 21.08-21.56 (21.34)
         \\
         & 7 & 9031$_{-1}^{+7}$ & 612$_{-2}^{+1}$ & 0.61$_{-0.04}^{+0.04}$ & 21.58-21.85 (21.71) & 0.73--1.13 (0.83) & 0.73--1.13 (0.91) & 21.16-21.67 (21.43)
         \\
         & 8 & 9089$_{-3}^{+22}$ & 619$_{-1}^{+2}$ & 0.60$_{-0.01}^{+0.02}$ & 21.55-21.65 (21.58) & 0.87--1.40 (1.05) & 0.87--1.40 (1.12) & 20.75-21.35 (21.09)
         \\
         & 9 & 9099$_{-3}^{+2}$ & 641$_{-1}^{+0}$ & 0.68$_{-0.03}^{+0.03}$ & 21.56-21.91 (21.68) & 1.00--1.34 (1.03) & 1.00--1.34 (1.13) & 20.89-21.62 (21.29)
         \\
         & 10 & 8908$_{-4}^{+2}$ & 580$_{-1}^{+3}$ & 0.60$_{-0.01}^{+0.01}$ & 21.54-21.58 (21.55) & 0.89--1.44 (1.08) & 0.89--1.44 (1.15) & 20.68-21.26 (21.02)
         \\
         & 11 & 8913$_{-1}^{+2}$ & 584$_{-0}^{+1}$ & 0.74$_{-0.04}^{+0.02}$ & 21.56-21.90 (21.76) & 0.91--1.23 (0.97) & 0.91--1.23 (1.11) & 21.17-21.77 (21.48)
         \\
         & 12 & 9167$_{-3}^{+2}$ & 645$_{-1}^{+1}$ & 0.59$_{-0.03}^{+0.02}$ & 21.55-21.74 (21.63) & 0.74--1.45 (0.97) & 0.74--1.44 (1.05) & 20.71-21.54 (21.19)
         \\
         & 13 & 8954$_{-4}^{+7}$ & 620$_{-1}^{+1}$ & 0.59$_{-0.03}^{+0.04}$ & 21.56-21.86 (21.66) & 0.77--1.33 (0.99) & 0.77--1.33 (1.03) & 20.83-21.5 (21.21)
         \\
         \hline
        B & 4 & 12422$_{-48}^{+33}$ & 1103$_{-20}^{+22}$ & 1.41$_{-0.02}^{+0.02}$ & 21.51-21.53 (21.52) & 1.53--1.71 (1.58) & -- & 21.29-21.4 (21.34)
        \\
         & 5 & 12417$_{-23}^{+25}$ & 1088 & 0.81$_{-0.17}^{+0.16}$ & 21.58-21.60 (21.59) & 1.66--1.95 (1.72) & -- & 20.55-20.79 (20.67)
         \\
         & 6 & 12380$_{-57}^{+27}$ & 1176$_{-22}^{+31}$ & 0.69$_{-0.11}^{+0.20}$ & 21.58-21.62 (21.60) & 1.38--1.48 (1.36) & -- & 20.91-20.92 (20.92)
         \\
         & 7 & 12292$_{-37}^{+20}$ & 1187$_{-9}^{+16}$ & 0.73$_{-0.08}^{+0.09}$ & 21.57-21.60 (21.59) & 1.21--1.44 (1.21) & -- & 21.06-21.07 (21.07)
         \\
         & 8 & 12554$_{-13}^{+38}$ & 1165$_{-15}^{+11}$ & 0.70$_{-0.08}^{+0.08}$ & 21.57-21.59 (21.58) & 1.55--2.01 (1.60) & -- & 20.60-20.73 (20.67)
         \\
         & 9 & 12129$_{-10}^{+6}$ & 1396$_{-6}^{+8}$ & 0.95$_{-0.01}^{+0.02}$ & 21.54-21.55 (21.55) & 1.40--1.49 (1.43) & -- & 21.01-21.11 (21.06)
         \\
         & 10 & 12347$_{-13}^{+21}$ & 1173$_{-9}^{+18}$ & 0.59$_{-0.03}^{+0.03}$ & 21.55-21.60 (21.58) & 1.74--1.81 (1.74) & -- & 20.42-20.43 (20.42)
         \\
         & 11 & 12369$_{-38}^{+5}$ & 1072$_{-29}^{+4}$ & 0.58$_{-0.08}^{+0.04}$ & 21.56-21.59 (21.58) & 1.55--2.09 (1.53)  & -- & 20.59-20.62 (20.61)
         \\
         & 12 & 12146$_{-45}^{+24}$ & 1174$_{-17}^{+26}$ & 0.96$_{-0.24}^{+0.23}$ & 21.57-21.59 (21.58) &  1.70--1.81 (1.64) & -- & 20.80-21.05 (20.93)
         \\
         & 13 & 12134$_{-21}^{+27}$ & 1258$_{-16}^{+30}$ & 0.98$_{-0.21}^{+0.14}$ & 21.57-21.58 (21.58) & 1.64--1.75 (1.57) & -- & 20.87-21.11 (20.99)
         \\
         \hline
         C & 4 & 25788$_{-24}^{+60}$ & 2092$_{-14}^{+49}$ & 1.22$_{-0.02}^{+0.04}$ & 21.54-21.69 (21.58) & 1.40--2.57 (1.68) & -- & 20.56-21.39  (21.11)
         \\
         & 5 & 25710$_{-68}^{+69}$ & 1938$_{-7}^{+6}$ & 1.36$_{-0.12}^{+0.06}$ & 21.55-21.85 (21.71) & 1.72--2.70 (1.75) & -- & 20.73-21.53 (21.31)
         \\
         & 6 & 26055$_{-36}^{+70}$ & 1891$_{-6}^{+5}$ & 1.41$_{-0.08}^{+0.03}$ & 21.68-22.19 (21.87) & 1.41--2.65 (1.65) & -- & 20.58-21.94 (21.60)
         \\
         & 7 & 25960$_{-8}^{+13}$ & 1939$_{-1}^{+4}$ & 1.43$_{-0.03}^{+0.01}$ & 21.66-21.85 (21.79) & 1.36--2.08 (1.35) & -- & 21.62-22.08 (21.84)
         \\
         & 8 & 25675$_{-41}^{+53}$ & 1935$_{-3}^{+4}$ & 1.41$_{-0.02}^{+0.02}$ & 21.57-21.85 (21.72) & 1.65--2.46 (1.65) & -- & 21.16-21.68 (21.47)
         \\
         & 9 & 25825$_{-33}^{+18}$ & 1963$_{-2}^{+5}$ & 1.21$_{-0.01}^{+0.02}$ & 21.54-22.03 (21.63) & 1.37--2.37 (1.63) & -- & 20.70-21.52 (21.20)
         \\
         & 10 & 25836$_{-16}^{+9}$ & 2021$_{-2}^{+3}$ & 1.40$_{-0.01}^{+0.02}$ & 21.50-21.81 (21.60) & 1.68--2.57 (1.66) & -- & 21.00-21.47 (21.34)
         \\
         & 11 & 25595$_{-4}^{+6}$ & 1836$_{-1}^{+1}$ & 1.40$_{-0.01}^{+0.02}$ & 21.50-21.70 (21.58) & 1.22--2.38 (1.60) & -- & 20.77-21.84 (21.37)
         \\
         & 12& 26026$_{-8}^{+15}$ & 1911$_{-2}^{+2}$ & 1.41$_{-0.03}^{+0.02}$ & 21.51-21.84 (21.71) & 1.55--2.42 (1.69) & -- & 20.87-21.92 (21.43)
         \\
         & 13 & 25990$_{-78}^{+45}$ & 1834$_{-6}^{+11}$ & 1.35$_{-0.11}^{+0.07}$ & 21.68-21.83 (21.77) & 1.84--2.42 (1.82) & -- & 20.83-21.70 (21.28)
         \\
        \hline
        \multicolumn{9}{l}{$^{a}$ Maximum velocity ($v_{max}$), width of each bin ($\Delta v$) and \logU\ values for each BAL with the 1-$\sigma$ error from the posterior PDF.} \\
        \multicolumn{9}{l}{$^{b}$ The range (minimum to maximum) of the \maxcol\ parameter across the velocity bins for each BAL,} \\
        \multicolumn{9}{l}{with the median value given in parentheses.} \\
        \multicolumn{9}{l}{$^{c,}$$^{d}$ Same as \maxcol\ parameter, but for \acont, \aline\ and $\log N_{H, corrected}$ respectively. }\\
    \end{tabular}
\end{table*}

\subsection{The variations in outflow properties across BAL profiles}

\begin{figure}
    \centering
    \includegraphics[viewport=0 80 1420 1150, width=0.85\textwidth,clip=true]{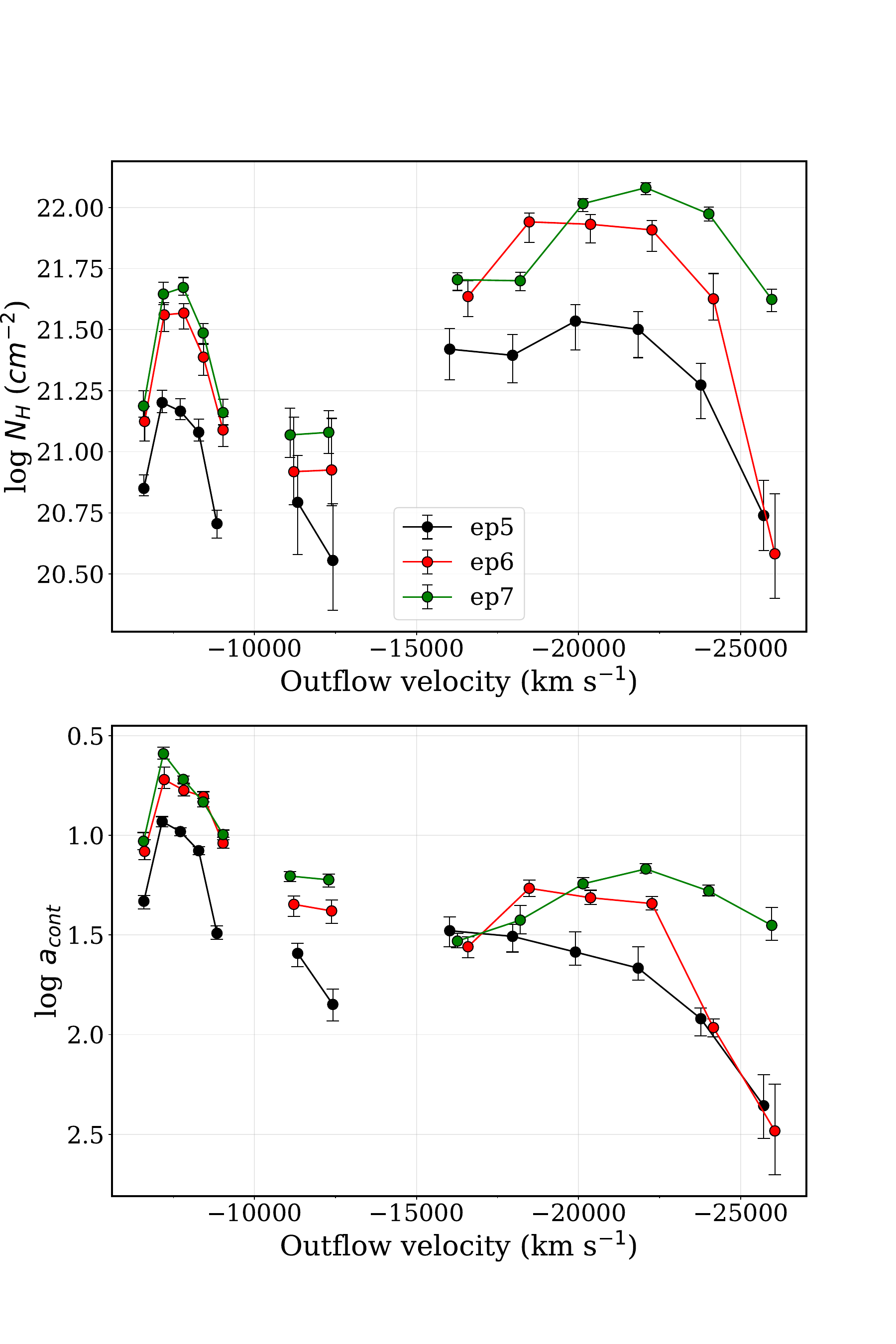}
    \caption{The figure shows how \SimBAL\ best-fit \NH\ and  \acont\ vary as a function of velocity for spectroscopic epochs 5 to 7. Error bars represent the $1\sigma$ uncertainties from the posterior probability  distributions of each velocity bin. Both \NH\ and \acont\ show nearly uniform variations across BAL-A and BAL-B, whereas BAL-C exhibits stronger velocity-dependent variability, with the largest changes occurring at the highest velocities.}
    \label{fig:vel_bins_simbal}
\end{figure}

The time evolution of various outflow parameters as shown in Figure~\ref{fig:simbal_param_vs_mjd} is derived from values averaged over velocity bins. 
As it misses the velocity dependence of these properties, it is important to also see how they vary across the BAL profile.
This is to verify that the variations in average values are not driven by a small number of outlier bins.
In Figure~\ref{fig:vel_bins_simbal}, we show how \NH\ and \acont\ vary as a function of velocity for epochs 5-7. We chose these epochs because they show a steady increase in absorption depth from an epoch where it was weak (epoch-5) to the strongest (epoch-7). 
Then, we identify which velocity regions in the BAL profile exhibit significant changes in outflow properties and assess whether any clear velocity-dependent preference is present.

In terms of variations across the absorption profile, BAL-A exhibits higher \NH\ and \acont\ values within its two central top-hat velocity bins ($\sim7,000-8,000$ \kms), with both parameters decreasing toward both higher and lower velocities across all epochs. Although we cannot draw definitive conclusions for BAL-B given that it consists of only two velocity bins, its \NH\ and \acont\ values are comparable to those of the nearest, highest-velocity bin of BAL-A. This suggests that BAL-B may be somehow connected to BAL-A, despite possessing a distinct profile. Meanwhile, BAL-C displays a clearly different kinematic structure; its velocity bins show a steady increase in both \NH\ and \acont\ starting from $\sim16,000$ \kms, peaking around $\sim18,000\text{--}24,000$ \kms, and steeply declining above $24,000$ \kms. This characteristic velocity dependence of key outflow parameters remains roughly consistent across all monitored epochs, only three of which are displayed in Figure~\ref{fig:vel_bins_simbal}.

As noted previously, a critical point to evaluate is whether the increases in these parameters are uniform across the absorption profiles between different epochs. Non-uniform variations would have significant implications for the time dependence of the average parameter values presented in Figure~\ref{fig:simbal_param_vs_mjd}. From this analysis, it is clear that the increases in \NH\ and \a\ (\acont\ and \aline) are roughly uniform across all BAL profiles, except at the highest velocities ($\geq 24,000$ \kms) of BAL-C. For BAL-A, between epoch 5 and epoch 7, all velocity bins show an approximate increase of $0.25\text{ dex}$ in \NH\ alongside an increase of $\sim 0.5$ in \acont. Interestingly, BAL-B exhibits nearly identical behavior, undergoing roughly the same parameter variations as BAL-A. 
In contrast, BAL-C displays clear non-uniformity in its parameter variations across its kinematic profile. Between epochs 5 and 7, velocity bins at $\leq 22,000$ \kms\ show a substantial increase of $0.5\text{ dex}$ in \NH\ and an increase of $0.25\text{--}0.4$ in \acont. Conversely, the velocity bins above $22,000$ \kms\ exhibit a much larger increase of $0.75\text{--}0.9\text{ dex}$ in \NH\ and an increase of $0.75\text{--}1$ in their \acont\ values, providing a clear indication that a significant fraction of gas is emerging at higher velocities. Consequently, the localized nature of these shifts implies that the multi-epoch increase in average parameter values for BAL-C plotted in Figure~\ref{fig:simbal_param_vs_mjd} may not fully capture the true amplitude of the variation across the entire absorption profile, even though the overall averaged trends remain valid.
%To further check the robustness of these best-fit parameters and their variations between epochs, we present a discussion based on the joint posterior probability distributions of \maxcol\ and \acont\ between epoch-5 and 7 in Appendix \ref{app:density_contours}.
We explore the physical mechanisms that could drive these variations in detail in Section~\ref{subsec:reasons_bal_variability}.

\subsubsection{2D posterior density distributions for BAL-A and BAL-C}
\label{app:density_contours}

To assess the robustness of the derived model parameters and verify whether the BAL variability observed between the epochs unambiguously represents a change in outflow parameters for each velocity bin, we analyze the joint posterior probability distributions obtained from our MCMC sampling.
For this, we chose \SimBAL\ fits of epoch-5 and epoch-7 during which the BAL has shown a significant increase in equivalent width within a short time scale of $\sim$1 yr in the rest-frame. 
Note that this pair of epochs is also used in Figure~\ref{fig:vel_bins_simbal} where the changes in the best-fit parameters are shown as a function of velocity.
Standard quality cuts were applied to the MCMC chains where we discarded the initial burn-in phase to eliminate dependence on initial conditions and implemented a log-likelihood threshold cut to retain only high-probability, well-converged regions of the parameter space. The remaining post-burn-in samples represent better marginalized posterior probability distributions for both epochs.

\begin{figure*}[htbp]
    \centering
    \begin{subfigure}{0.85\textwidth}
        \centering
        \includegraphics[viewport=0 0 1550 480, width=\textwidth, clip=true]{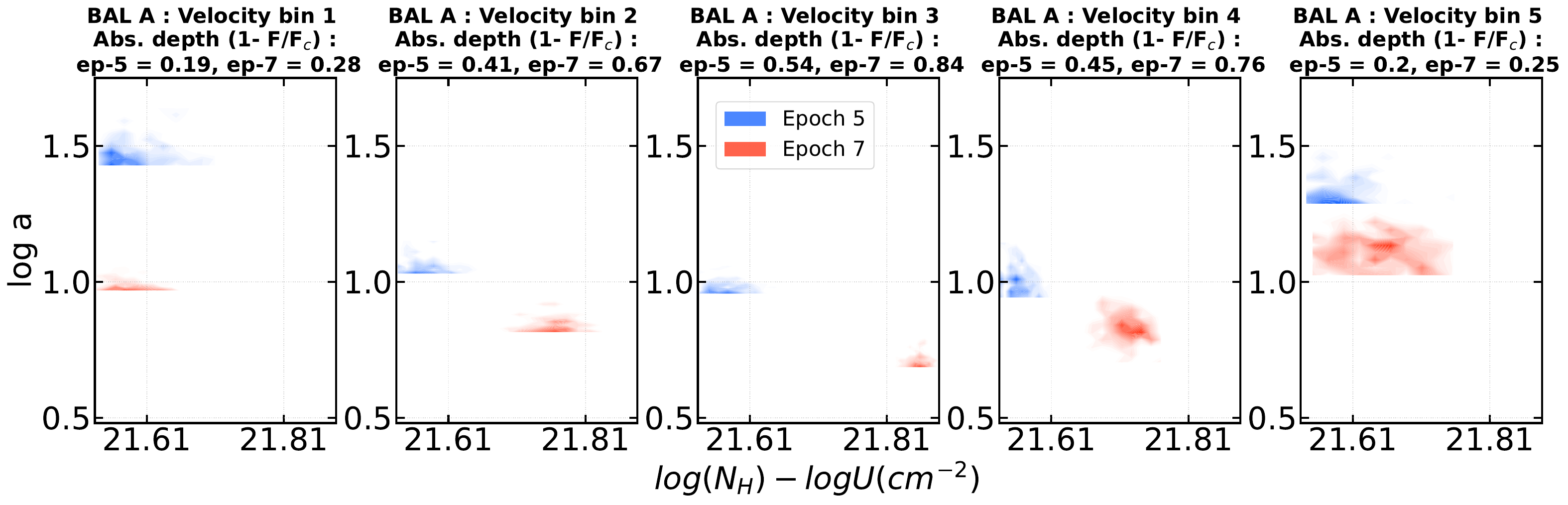}
        \label{fig:bal_a_density}
    \end{subfigure}
    \begin{subfigure}{\textwidth}
        \centering
        \includegraphics[viewport=0 0 1885 435, width=\textwidth, clip=true]{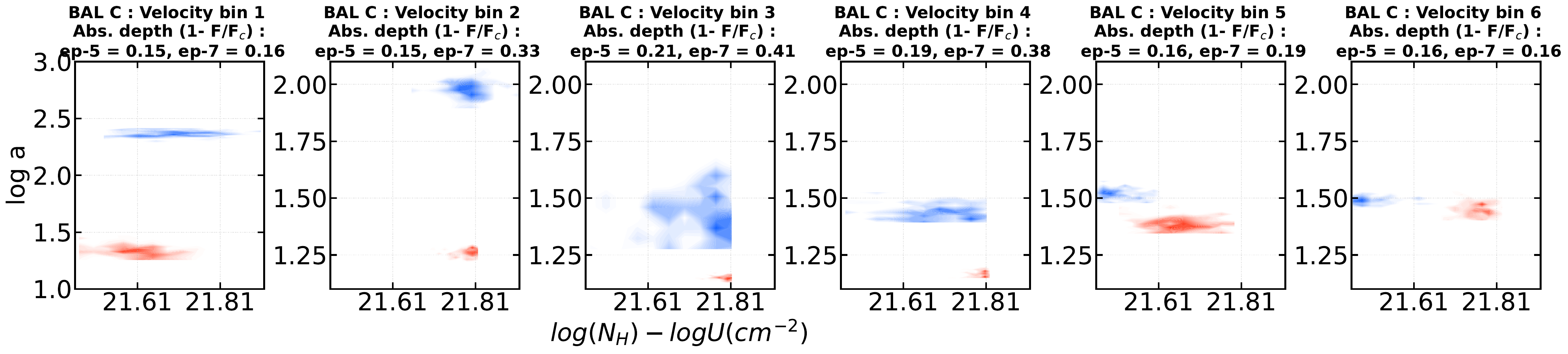}
        \label{fig:bal_c_density}
    \end{subfigure}
    \caption{The 2D posterior density distributions comparing the column-density parameter (\maxcol) and continuum covering-fraction parameter (\acont) between Epoch 5 and Epoch 7 for all the velocity bins of BAL-A (top panels) and BAL-C (bottom panels). The corresponding \civ\ absorption depth (1-$\frac{F_\lambda}{F_C}$ where $F_\lambda$ and $F_c$ are observed and continuum flux, respectively) in each velocity bin is also shown in the figure. Note that the absolute outflow velocity is decreasing as number of the velocity bin increases (left to right) for each BAL. The minimal overlap between the contours confirms that the difference in best-fit parameters derived from our MCMC fits are robust.}
    \label{fig:sdssJ1322_density_contours}
\end{figure*}

Figure~\ref{fig:sdssJ1322_density_contours} shows the 2D posterior density distributions comparing the column density parameter (\maxcol) and continuum covering-fraction parameter (\acont) between Epoch 5 and Epoch 7. 
For BAL-A (top panel) and BAL-C (bottom panel), the non-overlapping contours demonstrate that the parameter space occupied by the two epochs is distinct. The minimal overlap confirms that the difference in best-fit parameters derived from our MCMC fits are robust and not artifacts of parameter degeneracies or sampling noise. Consequently, this also illustrates a single-parameter variations cannot account for the observed spectral evolution, i.e. simultaneous changes in both \a\ and $\log N_{\mathrm{H}}$ are required to drive the variability seen in both BAL-A and BAL-C.
However, for a subset of velocity bins in BAL-C, the contours do overlap; this is likely driven by (1) the shallower profile of BAL-C, i.e., the density distributions for velocity bins with weaker absorption (smaller absorption depth, $\lesssim 0.3$), exhibit larger spread in the parameter space as shown in Figure~\ref{fig:sdssJ1322_density_contours}, and (2) the modest variations in \maxcol\ and \acont\ in the lower-velocity bins of BAL- C (Fig~\ref{fig:vel_bins_simbal}).

\section{Summary and Discussion}
\label{sec:discussion}

J132216.25+052446 is a BAL quasar at \zem=2.0498 that shows three different BALs spanning 6000-30000 \kms\ namely BAL-A (6000--10,000 \kms), BAL-B (10,000--13,000 \kms) and BAL-C (15,000--28,000 \kms). 
We chose this source from a sample of high-velocity BAL quasars \citep{aromal2023} for detailed spectral modeling using \SimBAL\ for the following reasons :
(1) The source has been closely spectroscopically monitored from 2011 to 2025, providing a long-baseline dataset that features an approximately yearly cadence in the observer's frame ($\sim$ 3-4 months in rest frame) from 2015 onward.
(2) The individual BAL components, each characterized by a distinct profile and velocity width, display substantial and diverse structural variability over the monitoring period. This includes multiple cycles of weakening and strengthening in BAL-A and BAL-B. Most notably, a broad, high-velocity absorption feature (BAL-C) emerged prior to epoch 6, spanning more than 10,000 \kms\ in width, before nearly disappearing after epoch 8. Furthermore, BAL-A exhibits possible line-locking signatures that may consist of five distinct, narrow \civ\ components \citep{aromal2022}. Although these components are blended at the lower spectral resolution of the subsequent SALT epochs, the higher quality epoch 2 and epoch 3 SDSS spectra is suggestive of the line-locking.
(3) In spite of BAL variability, the optical light curves in g-, r- and i-bands do not show large variations ($\leq$ 0.5 mag) from the recent ZTF data as shown in Fig~\ref{fig:lc}.

We carried out detailed, independent spectral modeling for 12 spectroscopic epochs using \SimBAL\ \citep{leighly2018} and extracted outflow parameters from the best-fit models. The key conclusion from our analysis is that while \logU\ stays roughly constant across all epochs, both \NH\ and covering fraction as parametrized by \a\ show large changes that successfully reproduce the observed BAL variability.
In the following subsections, we look at how these variations in outflow parameters can lead to changes in BAL profiles and also discuss what physical mechanisms can drive these variations in the context of previous BAL variability studies using \SimBAL.

\subsection{How do physical outflow properties affect BAL profiles?}

In this subsection, we use BAL-A as a representative case study to demonstrate that \logU\ and \NH\ are unambiguously constrained without significant parameter degeneracy when using multiple ionic transitions.
Furthermore, we examine how variations in \NH\ and \a\ distinctly alter the BAL-A profiles, demonstrating how their contrasting behaviors can break degeneracies and point towards a preferred physical driver.

\subsubsection{How do different transitions constrain \NH\ and \logU?}

\begin{figure}
    \centering
    \includegraphics[viewport=0 0 1050 500, width=0.85\textwidth,clip=true]{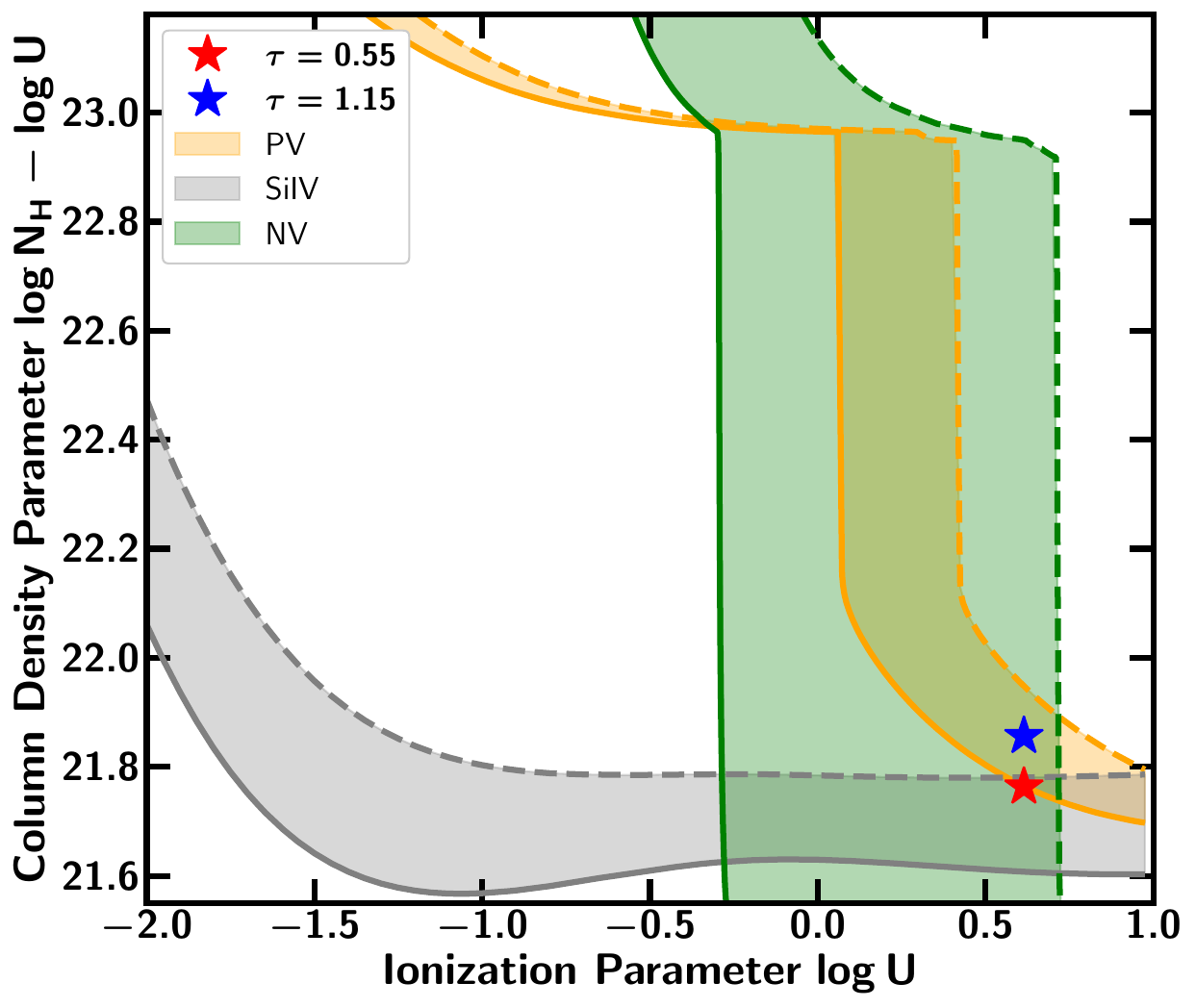}
    \caption{We show how the \siiv, \nv, and \pv\ transitions  constrain the outflow properties in column density--ionization parameter space for BAL-A. The contours map the allowed region of the parameter space for BAL-A across a covering fraction range, given an apparent optical depth ($\tau_{\rm app}$) evaluated at the mean best-fit solution of the two deepest velocity bins ($\sim$7,000--8,000~\kms) in epoch-7. The figure illustrates how these diagnostic transitions provide strict constraints on the \NH--\logU\ parameter space.}
    \label{fig:contour_plot}
\end{figure}

In Figure~\ref{fig:contour_plot}, we demonstrate how the \siiv, \nv, and \pv\ transitions constrain the outflow properties in column density--ionization parameter space (briefly summarized below; see Garcia et al., in prep., for details of the methodology). The contours for each transition map the allowed region of the parameter space for BAL-A across a covering fraction range, given an apparent optical depth ($\tau_{\rm app}$) evaluated at the mean best-fit solution of the two deepest velocity bins ($\sim 7,000$--$8,000$~\kms) in epoch-7. When generating these contours, we evaluate the minimum and maximum \a\ bounds within the selected velocity bins and inspect the resulting \SimBAL\ synthetic profiles to group transitions with similar apparent optical depths ($\tau_{\rm app} = 0.55$ for \pv\ and \siiv; $\tau_{\rm app} = 1.15$ for \nv). The solid and dashed lines of the contours represent these $\tau_{\rm app}$ values at \a$= 0.7$ and \a$= 0.8$, respectively. The best-fit \SimBAL\ model solution (blue stars) sits at the intersection of these contours, constraining the physical properties of the BAL outflow.

For BAL-A, the \siiv\ contours span a narrow interval in \maxcol\ that runs parallel to the \logU\ axis, effectively constraining \NH\ values. Conversely, the \nv\ contours constrain the ionization parameter values to be in the range of \logU$\sim 0 - 1$; this constraint covers a large range of \logU\ within our assumed \a\ bounds, but remains largely independent of \maxcol. Although a distinct detection of individual \pv\ lines remains ambiguous due to a low SNR and severe \lya\ forest contamination on the blue side, our model includes a weak \pv\ absorption component that falls well within our spectral coverage. Crucially, the inclusion of the \pv\ contours provides significantly tighter constraints on the ionization state, centering the BAL-A value at \logU\ $\sim 0.6$.
This underscores the need for high-resolution, high-S/N observations of \pv\ in future monitoring programs.

Furthermore, for BAL-C, it should be noted that the uncertainties in the best-fit values such as \logU\ may be underestimated, particularly given the lack of P V coverage. This may be partly due to the range of \logU\ values in the current SimBAL grids, which extends from \logU\ = -2 to +1.5 in steps of 0.05 dex. For BAL-C, the best-fit \logU\ value of $\sim$1.4 lies very close to the upper boundary of the grid, potentially affecting the uncertainties derived from the posterior distribution. As discussed in \ref{subsec:reasons_bal_variability}, we suspect that BAL-C may originate from a wind very close to the accretion disk, where the actual \logU\ could exceed the current upper limit. 
Therefore, for a more cautious interpretation, the inferred \logU\ value may be considered a lower limit. We believe this can be further addressed in future studies using SimBAL grids that cover a broader range of \logU\ values.

\subsubsection{How do variations in \NH\ or covering fraction parameter affect BAL profiles?}

\begin{figure*}
    \centering
    \includegraphics[viewport=0 0 1300 830, width=0.85\textwidth,clip=true]{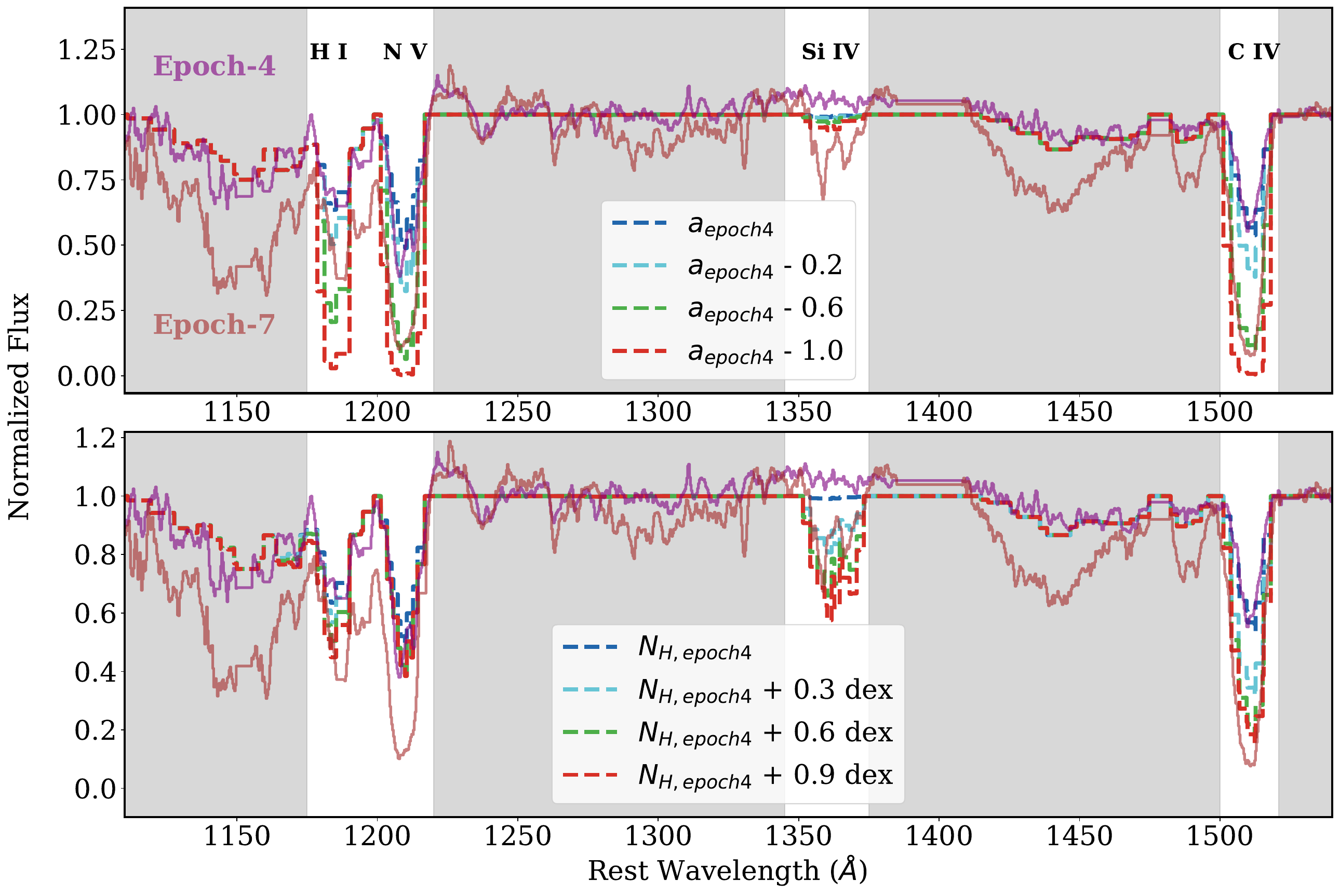}
    \caption{Synthetic BAL profiles from \SimBAL\ demonstrating how independent variations in \a\ (top) and \NH\ (bottom) alter the BAL-A absorption profiles (outside gray-shaded regions), evaluated relative to epoch 4 (weakest BAL-A; purple solid lines) and epoch 7 (strongest BAL-A; brown solid lines).   Top panel: Effect of increasing \acont\ by $0.2$, $0.6$, and $1.0$ from the best-fit epoch 4 value, keeping all other parameters constant. Bottom panel: Effect of increasing \NH\ by $0.3$, $0.6$, and $0.9$~dex from the best-fit epoch 4 value, keeping all other parameters constant.  Shaded regions mask spectral regions outside the BAL-A profiles. The epoch 7 spectrum is shown in both panels to illustrate the effects of varying each parameter on the observed profile strengthening. Increasing the covering fraction (decreasing \a) substantially strengthens the \civ, \nv, and \lya\ BALs while producing little change in \siiv. In contrast, increasing \NH\ strengthens the \civ\ and \siiv\ BALs but has negligible effects on \nv\ and \lya, failing to reproduce the epoch-7 spectrum in either case.}
    \label{fig:NH_acont_vary}
\end{figure*}

We demonstrate how variations in both \NH\ and covering fraction parameter (\a) are needed to reproduce the BAL-A variations observed as shown in Figure~\ref{fig:NH_acont_vary}.
For this, we consider epoch-4 where the BAL is weakest of all epochs and the best-fit \SimBAL\ parameters from this epoch.
Next, we create \SimBAL\ spectra with either increasing covering fraction (decreasing \a\ values) or  increasing column density (\NH) while keeping everything else similar to that of epoch-4.
Now, our aim is to check if these models can reproduce the epoch-7 spectrum (when the BAL is strongest as shown in Fig~\ref{fig:NH_acont_vary}) after varying either \a\ or \NH\ (see also Figures~10 and~12 of \citealt{leighly2018} for a similar analysis from a different source).
Note that by changing \a, we mean changing both \acont\ and \aline\ by similar values.

From  the top panel of Figure~\ref{fig:NH_acont_vary}, it is clear how changes in \a\ affect the BAL-A across different transitions, specifically \civ, \siiv, \nv\ and \lya.
As seen from the figure, a decrease of 0.6 from the \acont\ value in epoch-4 leads to stronger BALs in \civ, \nv\ and \lya\ that almost reproduce the epoch-7 spectrum.
But, it completely fails to produce the observed \siiv\ absorption which was absent in epoch-4 and emerges only when the \civ\ BAL is strong as in epoch-7.
This is a clear indication as to the nature of BAL variations in \J13\ which cannot be produced just by changing the covering fraction alone.
Next, we change \NH\ (keeping \acont\ constant) and see if there is a difference in profile variations. As \NH\ increases, the \civ\ and (unlike before) \siiv\ BALs also become stronger and roughly match the epoch-7 spectrum with an additional column density of 0.6 dex relative to epoch-4.
But here it does not lead to any comparable increase in \nv\ and \lya\ absorption and therefore fails to reproduce the epoch-7 spectrum.

These observations clearly demonstrate the necessity of varying both \NH\ and \acont\ to successfully reproduce the multi-epoch BAL variability in \J13. 
We find that, without a substantial increase in \NH, the new \siiv\ absorption feature cannot emerge during epoch 7, regardless of the increase in covering fraction. Similarly, variations in the covering fraction alone fail to reproduce the strengthening observed, especially in the \nv\ BAL.
{\it In summary, \J13\ represents a compelling case study where the complex nature of BAL variability is well recovered within the \SimBAL\ framework. This allows us to demonstrate the simultaneous importance of both \NH\ and \a\ changes in driving general BAL variability.}

\subsection{Location and energetics of the outflow}
\label{subsec:distance_bal}

Using the best-fit outflow properties from \SimBAL\ fits, we estimate the distance to the outflow and its kinetic luminosity for each BAL component. To do this, we assume a gas density of \nh\ $= 10^6 \text{ cm}^{-3}$ for all BAL components and a spherically uniform geometry with a global covering fraction of $\Omega = 0.2$ for the outflow. The hydrogen ionizing photon rate, $Q_H = 2.7 \times 10^{56} \text{ s}^{-1}$, is  calculated by fitting a mean quasar SED \citep{richards2006} to the multi-wavelength photometric data available for \J13\ and integrating the photon flux below the hydrogen ionization energy (see \citealt{aromal2022}). Under these conditions, one can estimate the distance, $R_{BAL}$, directly from the definition of the ionization parameter ($U = Q_H / 4 \pi n_H R_{BAL}^2 c$), which then allows us to compute the kinetic luminosity, $L_{KE}$. For this, we consider the average values and propagated errors of \logU\ ($0.59 \pm 0.02$, $0.84 \pm 0.04$, and $1.36 \pm 0.01$ cm$^{-2}$ for BAL-A, B, and C, respectively) and the corrected \NH\ ($21.17 \pm 0.18$, $20.86 \pm 0.26$, and $21.40 \pm 0.20$ for BAL-A, B, and C, respectively). This gives parsec-scale distances of $4.41 \pm 0.09$ pc, $3.30 \pm 0.17$ pc, and $1.81 \pm 0.03$ pc for BAL-A, B, and C, respectively. For BAL-A, this distance estimate agrees well with an outflow located beyond the broad emission-line region (BLR), supporting the finding by \citet{aromal2022} that some of the emission line flux is also absorbed by BAL-A when the trough became strong (e.g., at epoch-7). Note that BAL-C, which shows significant profile changes after its emergence and subsequent near disappearance, is possibly located much closer to the accretion disk compared to BAL-A and B, which are situated further away. 
Although the absolute distance estimates are subject to considerable uncertainties, the relative distance ordering derived above remains useful for interpreting the physical mechanisms driving the observed variability.
Similarly, utilizing the respective outflow velocities, the estimated $L_{KE}$ ($= 4 \pi \mu m_p \Omega R_{BAL} N_H v^3$ where the mean molecular weight $\mu$ is assumed to be 1.4) are $(6.1 \pm 2.5) \times 10^{43}$ erg s$^{-1}$, $(7.5 \pm 4.5) \times 10^{43}$ erg s$^{-1}$, and $(6.5 \pm 3.0) \times 10^{44}$ erg s$^{-1}$ for BAL-A, B and C respectively. 
Note that these estimates are subject to uncertainties in the assumed outflow densities and should therefore be interpreted with caution.
%Assuming a bolometric luminosity of $L_{bol} = 10^{47.01}$ erg s$^{-1}$, this gives an $L_{KE}/ L_{bol}$ ratio of $0.06\% \pm 0.02\%$, $0.07\% \pm 0.04\%$, and $0.64\% \pm 0.29\%$ for BAL-A, B, and C, respectively.

\subsection{What leads to BAL variability in \J13?}
\label{subsec:reasons_bal_variability}

\begin{figure}
    \centering
    \includegraphics[viewport=25 50 1800 1000, width=0.85\textwidth,clip=true]{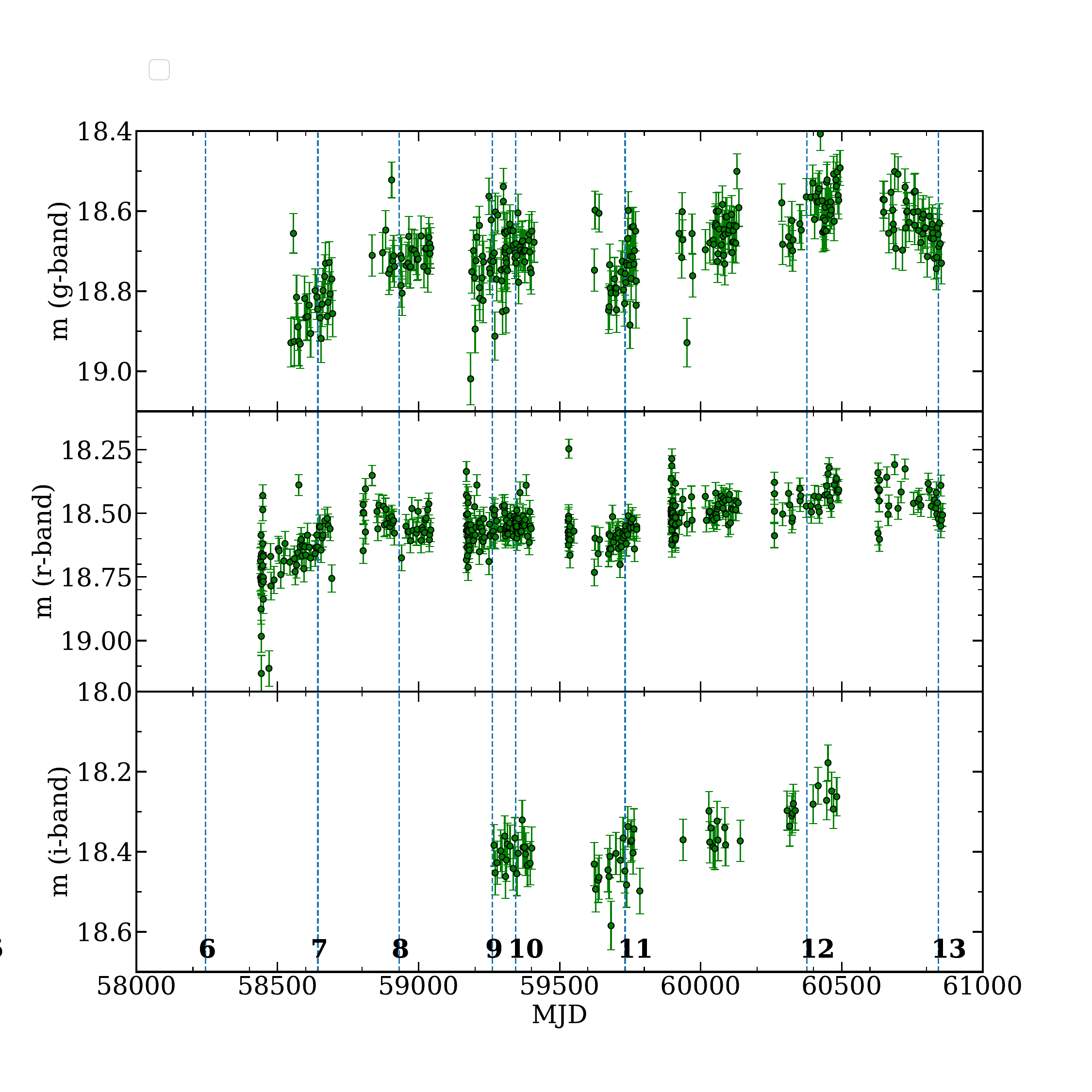}
    \caption{This figure shows ZTF light curves in g (top), r (middle) and i (bottom) bands spanning from year 2018 to 2025 (covering epoch-7 to epoch-13). The epoch MJDs are shown in dotted blue vertical lines with the epoch numbers mentioned at the bottom of the figure. The light curves show a maximum change of the order of $\sim 0.4$ mag which does not appear sufficient to produce the large changes in \logU\ required to explain the observed BAL variability.}
    \label{fig:lc}
\end{figure}

In the literature, BAL variability is mainly attributed to two mechanisms, (i) changes in ionization state of the cloud as it responds to continuum flux variations \citep[e.g.,][]{Capellupo2012, Filiz2013, wang2015, rogerson2018} and (ii) changes in column density or covering fraction due to the transiting of the absorber across our line of sight or more subtly, flow instabilities or a dynamical evolution of the flow would affect these parameters on short time scales \citep{capellupo2011, Muzahid2016, green2023, paola2025}.
%However, as discussed by \citet{hamann2019}, in a clumpy and inhomogeneous absorber, transverse motions can sometimes lead to complex, coupled variations in the ionization parameter (hence ionic column densities) and covering fraction, making it difficult to distinguish changes in ionization from changes in the absorber's line-of-sight structure.
However, as discussed by \citet{hamann2019}, in a clumpy and inhomogeneous absorber, transverse motions can lead to apparent changes in the ionization parameter (hence ionic column densities), and conversely, variations in the ionizing flux can sometimes alter the effective covering fraction without transverse motions, making it difficult to distinguish changes in ionization from changes in the absorber's line-of-sight structure.
This caveat should be kept in mind when considering simplified scenarios in which BAL variability is attributed to changes in only one or two outflow properties. In the following subsections, we investigate which parameter(s) can best explain the observed variability trends in \J13.

\subsubsection{Changes in ionization state of absorbing gas}
We consider the first possibility of changing ionization state of the cloud. Our \SimBAL\ results indicate that the ionization parameter stays more or less constant within uncertainties for all the BAL components throughout our monitoring.
%It is also clear from our SimBAL runs that just changing the ionization parameter keeping everything else constant does not reproduce the variability seen in this source.
There are multiple lines of observational evidence supporting this result. 
First one is the recent optical light curves from ZTF \citep{ztf_ref} which do not show any large continuum variations in g-, r- and i-bands as shown in Figure~\ref{fig:lc}.
The ZTF coverage (2018--2025) that coincides with epoch-7 to epoch-13 shows maximum variations of the order of $\sim0.4$ mag in all the photometric bands.
If this lack of variability translates to the rest-frame EUV part of the SED that dominates the ion fraction of highly ionized species, the \logU\ changes required to lead to the observed strong BAL variations are not expected.
Although we observe a tentative correlation between fractional variations of optical band flux and \civ\ equivalent width in \citet{aromal2022}, we realize this alone cannot prove that continuum flux drives BAL variability.
%Note that these light curves lack coverage in the rest-frame EUV, the part of the SED that primarily affects the ion fraction of highly ionized species.

Secondly, the \civ\ broad emission line shows little variation across our spectroscopic epochs which again suggests modest ionizing flux variations that may not lead to the BAL variations observed in this source. It is good to keep in mind that inner outflows can sometimes lead to shielding of the disk continuum, resulting in ``spectral holidays'' \citep{dehghanian2019} with only small emission-line variations.
If the incident SED is filtered by the inner outflows, which in our case would be BAL-C, that could affect outflows at larger radii such as BAL-A (see \S\ref{subsec:distance_bal}). 
Studies such as \citet{yi2026} have proposed ``shielding" to explain the absorption line variations of outflows at larger distances when multiple outflows are located at different spatial scales. 
However, in our case, even though such a scenario is possible, given the \NH\ (and also the relatively smaller covering fraction) of BAL-C, the shielding will not be strong enough to significantly change the ion-fractions of highly ionized species such as \civ, \siiv\ and \nv. This was shown in \citet{aromal2025} where the shielding of the incident SED was shown to affect the lower-ionization species such as \aliii\ and \mgii\ more than highly ionized species in an outflow further away (especially when shielding wind log(\NH) $<$ 23 $cm^{-2}$).
This further suggests that the presence of BAL-C may not be directly related to the variability observed in BAL-A.

\begin{figure*}
    \centering
    \includegraphics[viewport=0 0 1300 500, width=0.85\textwidth,clip=true]{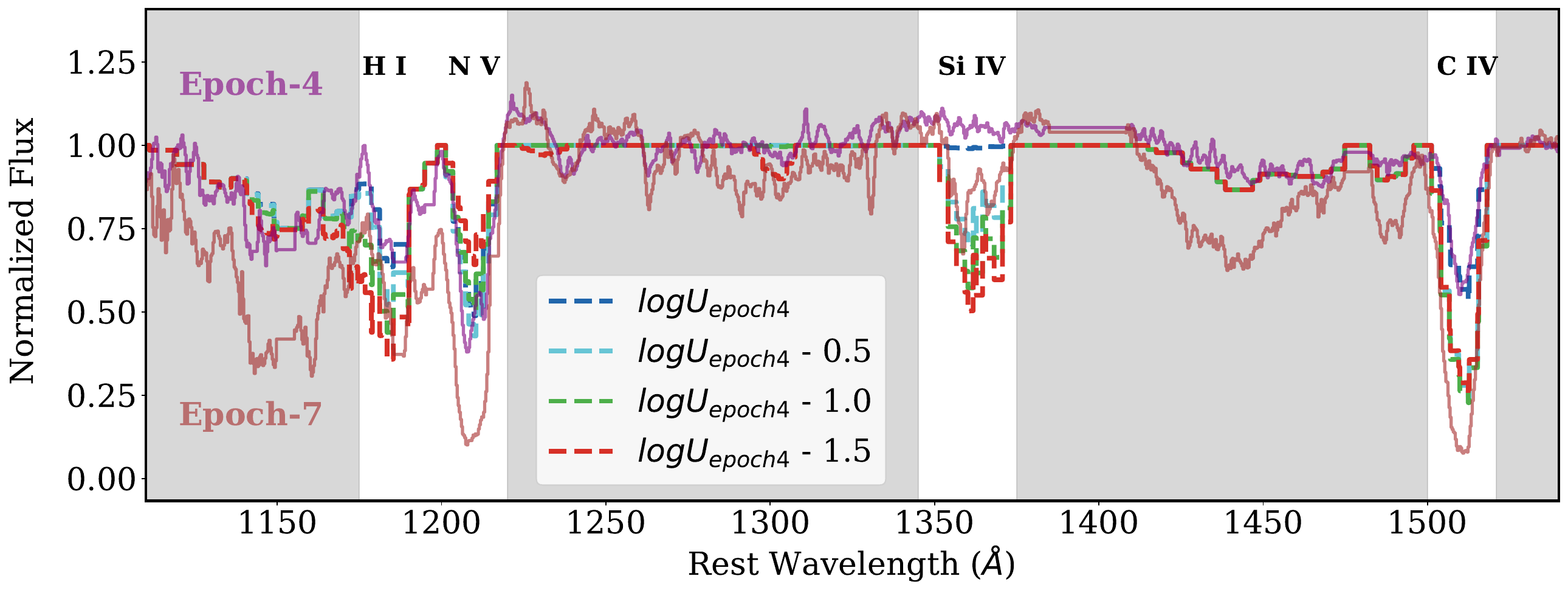}
    \caption{Similar to Figure~\ref{fig:NH_acont_vary}, but showing synthetic BAL profiles from \SimBAL\ demonstrating how  variations in \logU\ alone (keeping \NH\ and \a\ constant) alter the BAL-A absorption profile, evaluated relative to epoch 4 (weakest BAL-A; purple solid lines) and epoch 7 (strongest BAL-A; brown solid lines) cannot account for the observed spectral variations in all the lines. A decrease in \logU\ sufficient to produce stronger Si IV absorption would lead to little or no change, or even a considerable decrease, in N V absorption, contrary to the observed variations.} %\Aromal{improve the figure %Is this a new figure?  Should mention in ref report.}}
    \label{fig:logU_vary}
\end{figure*}

%Lastly, we suspect BAL-A is a complex of 5 line-locked \civ\ NALs (see Figure 1 in \citet{aromal2022}). We could not confirm this due to the insufficient resolution of SDSS and SALT, but we clearly see a component separation close to \civ\ doublet separation. Now, if this is indeed the case, variations in ionizing flux will definitely affect the delicate fine tuning, especially in \logU\ that is required for line-locking to occur (see \citet{lewis2023} for details). This can also be a possible argument against ionization changes leading to variability.
Lastly, we investigate whether changes in \logU\ alone can explain the variability observed in \J13, following an approach similar to that shown in Fig.~\ref{fig:NH_acont_vary}. We adopt the best-fit parameters from epoch-4 and vary \logU\ while keeping \a\ and \NH\ fixed to examine the resulting changes in the BAL profiles. The results are shown in Fig.~\ref{fig:logU_vary}, where the observed epoch-7 spectrum is also plotted for comparison.
We consider only decreases in \logU, as a lower ionization parameter is required to produce stronger \siiv\ absorption, as observed in epoch-7, based on the \logU-ion fraction curves \citep{Hamann1997}. 
As evident from the figure, a decrease in \logU\ sufficient to produce stronger Si IV absorption would lead to little or no change, or even a considerable decrease, in N V absorption, contrary to the observed variations. 
%This is expected since the ion fraction of the highly ionized species such as \nv\ decreases significantly with decreasing \logU.
This demonstrates the opposing trends in \nv\ absorption relative to \civ\ and \siiv\ as \logU\ decreases, inconsistent with the comparable increases in the \civ\ and \nv\ BAL equivalent widths between epochs. These results further disfavor changes in ionization as the dominant mechanism driving the BAL variability in \J13.
However, it is worth noting that even small changes in \logU\ can sometimes lead to substantial changes in the covering fraction, though this depends on the specific value of \logU\ and the nature of partial covering (e.g., uniform or power-law) \citep[e.g.][]{yi2026}. This complex interdependence between outflow properties further highlights the challenges in identifying the drivers of BAL variability and calls for caution when interpreting the observations using simplified scenarios.  A coherent physical model of the wind is required to reliably interpret the causes of the complex spectral changes observed in BAL quasar spectra.

\subsubsection{Changes in covering fraction and/or column density}
Next we look at the other scenario where the covering fraction and/or column density changes occur in the BAL absorber which is the preferred picture based on our \SimBAL\ analysis presented in this paper.
In the first study of variability using \SimBAL, \citet{green2023} found that covering fraction parameter  was primarily responsible for the observed BAL variability in WPVS 007.
Although a new absorbing gas that passes through our line of sight explains such variability, this would also require considerable changes in \NH\, which their analysis showed were not present.
They argued that this is consistent with the formation and dissipation of gas clumps along our line of sight which can produce large changes in effective covering fraction while maintaining similar \NH\ values.
Other possible mechanisms include changing dusty torus height especially when our line of sight passes through the edge of the torus \citep{leighly2015}.
This can introduce variability in two ways, (i) a changing scale height of the torus can affect the obscuration of the continuum and (ii) it can also affect the continuum as seen by an absorber at larger distances and changes the relative covering fraction \citep{leighly2018}.
In other work, \citet{paola2025} also found that covering fraction changes better explain BAL variability in a high redshift quasar J164653.72+243942.2 that hosts an extremely high velocity BAL with velocities greater than 40,000 \kms.

In our case, we find that changes in the covering fraction parameter along with considerable variations in \NH\ (although differing in their relative strengths) are the main drivers of the variability observed across BAL-A, BAL-B, and BAL-C.
%The different physical scenarios discussed in \citet{green2023} are generally applicable here, however, explaining our results may
Thus, \J13\ varies differently compared to WPVS 007 and J164653.72+243942.2 and may require additional gas entering our line of sight (LoS), given that our modeling indicates considerable changes on the order of $\geq 0.5\text{ dex}$ in \NH\ across all components.
However, for BAL-A, we observe a distinct, possibly line-locked kinematic profile that is remarkably well-preserved throughout the entire monitoring. This seems unlikely if a large quantities of completely unrelated gas were simply transiting across the LoS.
Also, the changes in both \NH\ and \a\ are roughly uniform across BAL-A between epochs that again suggests a common origin of variability across the flow.
These conclusions may imply that the absorbing material responsible for BAL-A is  undergoing a localized dynamical evolution such as clump formation followed by subsequent dissipation where a small fraction of its structure may physically transits into or out of the LoS.
This scenario is consistent with the results from time-dependent radiation-hydrodynamics simulations \citep{proga2015, dyda2020} that have shown irradiated outflowing clouds dynamically disrupt and dissipate via thermal heating effects and Rayleigh–Taylor/Richtmyer–Meshkov instabilities as they evolve, while continuously reforming in situ via thermal instability.
%This may explain why changes in \a\ plays an important role in explaining BAL-A variability compared to BAL-C.
%Hence, this may be a indication that possible instabilities inside the flow that lead to the formation of clumps etc. are most likely responsible for the variability.

Conversely, BAL-C exhibits a more complex variability behavior; it emerges suddenly, undergoes a distinct shift in its kinematic profile by the subsequent epoch (accompanied by an increase in the centroid velocity of the BAL), and then near-completely disappears in the following epochs. In our \SimBAL\ analysis, BAL-C shows relatively larger changes in \NH, which are accompanied by similar variations in \a. This behavior may trace an outflow structure physically transiting into our line of sight close to the accretion disk potentially representing a recently launched wind. This interpretation is supported by (i) the component's relatively higher \logU\ value, (ii) the higher \a\ values as the relative covering fraction will be smaller closer to the continuum source, (iii) the remarkably short timescales over which it formed across a broad range of high velocities, and its subsequent disappearance. Additionally, such a dynamic geometry naturally accounts for the large, highly non-uniform variations observed in both \NH\ and \a\ across the BAL-C profile during our monitoring campaign.
Continued monitoring (in particular at higher spectral
resolution) of this interesting source will provide further insights into this interesting system.

\subsection{Implications for BAL variability studies}
This work, together with previous \SimBAL\ studies of BAL variability \citep{green2023,paola2025}, has important implications for our understanding of BAL outflows and the physical origin of BAL variability. Although these studies are based on only three quasars and are therefore not statistically representative of the overall BAL population, they demonstrate the power of detailed spectral synthesis modeling using \SimBAL\ to disentangle the physical mechanisms driving BAL variability. 
In all three sources, changes in covering fraction emerge as the dominant mechanism capable of reproducing the observed BAL variability, with \J13\ additionally exhibiting variations in \NH.

Rapid BAL variability on rest-frame timescales of months is generally expected to arise from gas located close to the central engine, where the dynamical evolution of the outflow can naturally alter its projected covering of the continuum source. By contrast, although continuum-driven ionization changes have frequently been invoked to explain BAL variability, any clear observational evidence linking continuum variations to changes in \logU\ remains limited, with most existing arguments being qualitative and mostly based on \civ\ BALs studied in isolation.
Notably, both this work and \citet{paola2025} investigated quasars exhibiting coordinated variability among multiple BAL components, a phenomenon often regarded as strong evidence for ionization-driven variability. However, our detailed \SimBAL\ modeling indicates that changes in covering fraction and \NH\ provide a better explanation for the observed BAL variations. These results highlight the importance of spectral modeling using multiple transition lines in breaking parameter degeneracies and identifying the changes in physical parameters that drive BAL variability.

It is well established that high-velocity BALs tend to exhibit considerably stronger variability than their low-velocity counterparts \citep{gibson2009, Filiz2013, yi2019b, aromal2023}. It therefore remains to be investigated whether the trends observed in \J13\ indicate that variations in covering fraction and/or \NH\ remain important drivers of BAL variability, particularly at high velocities, across the broader BAL quasar population.

\section*{Acknowledgements}
This work is supported by the Natural Science and Engineering Research Council (NSERC) RGPIN-2021- 04157 and a Western Research Leadership Chair Award. 
Based on observations collected at Southern African Large Telescope (SALT; Program IDs 2015-1-SCI-005, 2015-2-SCI-026, 2018-1-SCI-009, 2019-1-SCI-019, 2019-2-SCI-016, 2020-2-SCI-014, 2021-1-SCI-005, 2022-1-SCI-015, 2024-1-SCI-013 and 2025-1-SCI-009).
This research was enabled in part by support provided by the Digital Research Alliance of Canada (alliancecan.ca).
Support for {\tt SimBAL} development and analysis is provided by NSF Astronomy and Astrophysics Grants No. 1518382, 2006771, 2007023, and 2606905. 
J.K.K. acknowledges financial support through the French Agence Nationale de la Recherche (ANR) under grant number ANR-24-CE31-7454 (CI-CNM).
AI tools were used to suggest language improvements within the manuscript.

Based on observations obtained with the Samuel Oschin Telescope 48-inch and the 60-inch Telescope at the Palomar
Observatory as part of the Zwicky Transient Facility project. ZTF is supported by the National Science Foundation under Grants
No. AST-1440341 and AST-2034437 and a collaboration including current partners Caltech, IPAC, the Oskar Klein Center at
Stockholm University, the University of Maryland, University of California, Berkeley , the University of Wisconsin at Milwaukee,
University of Warwick, Ruhr University, Cornell University, Northwestern University and Drexel University. Operations are
conducted by COO, IPAC, and UW.

Funding for the Sloan Digital Sky Survey IV has been provided by the Alfred P. Sloan Foundation, the U.S. Department of Energy Office of Science, and the Participating Institutions. SDSS acknowledges support and resources from the Center for High-Performance Computing at the University of Utah. The SDSS web site is www.sdss4.org.

SDSS is managed by the Astrophysical Research Consortium for the Participating Institutions of the SDSS Collaboration including the Brazilian Participation Group, the Carnegie Institution for Science, Carnegie Mellon University, Center for Astrophysics | Harvard \& Smithsonian (CfA), the Chilean Participation Group, the French Participation Group, Instituto de Astrofísica de Canarias, The Johns Hopkins University, Kavli Institute for the Physics and Mathematics of the Universe (IPMU) / University of Tokyo, the Korean Participation Group, Lawrence Berkeley National Laboratory, Leibniz Institut für Astrophysik Potsdam (AIP), Max-Planck-Institut für Astronomie (MPIA Heidelberg), Max-Planck-Institut für Astrophysik (MPA Garching), Max-Planck-Institut für Extraterrestrische Physik (MPE), National Astronomical Observatories of China, New Mexico State University, New York University, University of Notre Dame, Observatório Nacional / MCTI, The Ohio State University, Pennsylvania State University, Shanghai Astronomical Observatory, United Kingdom Participation Group, Universidad Nacional Autónoma de México, University of Arizona, University of Colorado Boulder, University of Oxford, University of Portsmouth, University of Utah, University of Virginia, University of Washington, University of Wisconsin, Vanderbilt University, and Yale University.

\section*{Data Availability}
Data used in this work are obtained using SALT. Raw data will become available for public use 1.5 years after the observing date at https://ssda.saao.ac.za/.

\bibliography{mybib_bal}{}

\begin{thebibliography}{}
\expandafter\ifx\csname natexlab\endcsname\relax\def\natexlab#1{#1}\fi
\providecommand{\url}[1]{\href{#1}{#1}}
\providecommand{\dodoi}[1]{doi:~\href{http://doi.org/#1}{\nolinkurl{#1}}}
\providecommand{\doeprint}[1]{\href{http://ascl.net/#1}{\nolinkurl{http://ascl.net/#1}}}
\providecommand{\doarXiv}[1]{\href{https://arxiv.org/abs/#1}{\nolinkurl{https://arxiv.org/abs/#1}}}

\bibitem[{N. {Arav} {et~al.}(2005){Arav}, {Kaastra}, {Kriss}, {Korista}, {Gabel}, \& {Proga}}]{arav2005}
{Arav}, N., {Kaastra}, J., {Kriss}, G.~A., {et~al.} 2005, \bibinfo{title}{{X-Ray/Ultraviolet Campaign on the Mrk 279 AGN Outflow: Constraining Inhomogeneous Absorber Models},} \apj, 620, 665, \dodoi{10.1086/425560}

\bibitem[{N. {Arav} {et~al.}(2018){Arav}, {Liu}, {Xu}, {Stidham}, {Benn}, \& {Chamberlain}}]{arav2018}
{Arav}, N., {Liu}, G., {Xu}, X., {et~al.} 2018, \bibinfo{title}{{Evidence that 50\% of BALQSO Outflows Are Situated at Least 100 pc from the Central Source},} \apj, 857, 60, \dodoi{10.3847/1538-4357/aab494}

\bibitem[{P. {Aromal} {et~al.}(2025){Aromal}, {Srianand}, {Gallagher}, {Vivek}, \& {Petitjean}}]{aromal2025}
{Aromal}, P., {Srianand}, R., {Gallagher}, S.~C., {Vivek}, M., \& {Petitjean}, P. 2025, \bibinfo{title}{{Transient LoBALs at High Velocities: A Case of Extreme Broad Absorption Line Variability in J115636.82+085628.9},} \apj, 990, 146, \dodoi{10.3847/1538-4357/adf4de}

\bibitem[{P. {Aromal} {et~al.}(2021){Aromal}, {Srianand}, \& {Petitjean}}]{Aromal2021}
{Aromal}, P., {Srianand}, R., \& {Petitjean}, P. 2021, \bibinfo{title}{{Correlated time variability of multicomponent high-velocity outflows in J162122.54+075808.4},} \mnras, 504, 5975, \dodoi{10.1093/mnras/stab1299}

\bibitem[{P. {Aromal} {et~al.}(2022){Aromal}, {Srianand}, \& {Petitjean}}]{aromal2022}
{Aromal}, P., {Srianand}, R., \& {Petitjean}, P. 2022, \bibinfo{title}{{Coordinated time variability of multi-phase ultra-fast outflows in J132216.25 + 052446.3},} \mnras, 514, 1975, \dodoi{10.1093/mnras/stac1460}

\bibitem[{P. {Aromal} {et~al.}(2023){Aromal}, {Srianand}, \& {Petitjean}}]{aromal2023}
{Aromal}, P., {Srianand}, R., \& {Petitjean}, P. 2023, \bibinfo{title}{{Time variability of ultra fast BAL outflows using SALT: C IV equivalent width analysis},} \mnras, 522, 6374, \dodoi{10.1093/mnras/stad1370}

\bibitem[{P. {Aromal} {et~al.}(2024){Aromal}, {Srianand}, \& {Petitjean}}]{Aromal2024}
{Aromal}, P., {Srianand}, R., \& {Petitjean}, P. 2024, \bibinfo{title}{{Time variability of ultra-fast BAL outflows using SALT: C IV absorption depth based analysis},} \mnras, 527, 12298, \dodoi{10.1093/mnras/stae018}

\bibitem[{M. {Asplund} {et~al.}(2009){Asplund}, {Grevesse}, {Sauval}, \& {Scott}}]{asplund2009}
{Asplund}, M., {Grevesse}, N., {Sauval}, A.~J., \& {Scott}, P. 2009, \bibinfo{title}{{The Chemical Composition of the Sun},} \araa, 47, 481, \dodoi{10.1146/annurev.astro.46.060407.145222}

\bibitem[{S. {Balashev} {et~al.}(2025){Balashev}, {Noterdaeme}, {Gupta}, {Krogager}, {Combes}, {L{\'o}pez}, {Petitjean}, {Omont}, {Srianand}, \& {Cuellar}}]{balashev2025}
{Balashev}, S., {Noterdaeme}, P., {Gupta}, N., {et~al.} 2025, \bibinfo{title}{{Quasar radiation transforms the gas in a merging companion galaxy},} \nat, 641, 1137, \dodoi{10.1038/s41586-025-08966-4}

\bibitem[{M. {Bischetti} {et~al.}(2024){Bischetti}, {Choi}, {Fiore}, {Feruglio}, {Carniani}, {D'Odorico}, {Ba{\~n}ados}, {Chen}, {Decarli}, {Gallerani}, {Hlavacek-Larrondo}, {Lai}, {Leighly}, {Mazzucchelli}, {Perreault-Levasseur}, {Tripodi}, {Walter}, {Wang}, {Yang}, {Zanchettin}, \& {Zhu}}]{bischetti2024}
{Bischetti}, M., {Choi}, H., {Fiore}, F., {et~al.} 2024, \bibinfo{title}{{Multiphase Black Hole Feedback and a Bright [C II] Halo in a LoBAL Quasar at z {\ensuremath{\sim}} 6.6},} \apj, 970, 9, \dodoi{10.3847/1538-4357/ad4a77}

\bibitem[{D.~A.~H. Buckley {et~al.}(2005)Buckley, Charles, Nordsieck, \& O'Donoghue}]{buckley2005}
Buckley, D. A.~H., Charles, P.~A., Nordsieck, K.~H., \& O'Donoghue, D. 2005, \bibinfo{title}{The Southern African Large Telescope project,} Proceedings of the International Astronomical Union, 1, 1–12, \dodoi{10.1017/S1743921306000202}

\bibitem[{E.~B. {Burgh} {et~al.}(2003){Burgh}, {Nordsieck}, {Kobulnicky}, {Williams}, {O'Donoghue}, {Smith}, \& {Percival}}]{Burgh2003}
{Burgh}, E.~B., {Nordsieck}, K.~H., {Kobulnicky}, H.~A., {et~al.} 2003, in Society of Photo-Optical Instrumentation Engineers (SPIE) Conference Series, Vol. 4841, Instrument Design and Performance for Optical/Infrared Ground-based Telescopes, ed. M.~{Iye} \& A.~F.~M. {Moorwood}, 1463--1471, \dodoi{10.1117/12.460312}

\bibitem[{D.~M. {Capellupo} {et~al.}(2011){Capellupo}, {Hamann}, {Shields}, {Rodr{\'\i}guez Hidalgo}, \& {Barlow}}]{capellupo2011}
{Capellupo}, D.~M., {Hamann}, F., {Shields}, J.~C., {Rodr{\'\i}guez Hidalgo}, P., \& {Barlow}, T.~A. 2011, \bibinfo{title}{{Variability in quasar broad absorption line outflows - I. Trends in the short-term versus long-term data},} \mnras, 413, 908, \dodoi{10.1111/j.1365-2966.2010.18185.x}

\bibitem[{D.~M. {Capellupo} {et~al.}(2012){Capellupo}, {Hamann}, {Shields}, {Rodr{\'\i}guez Hidalgo}, \& {Barlow}}]{Capellupo2012}
{Capellupo}, D.~M., {Hamann}, F., {Shields}, J.~C., {Rodr{\'\i}guez Hidalgo}, P., \& {Barlow}, T.~A. 2012, \bibinfo{title}{{Variability in quasar broad absorption line outflows - II. Multi-epoch monitoring of Si IV and C IV broad absorption line variability},} \mnras, 422, 3249, \dodoi{10.1111/j.1365-2966.2012.20846.x}

\bibitem[{H. {Choi} {et~al.}(2022{\natexlab{a}}){Choi}, {Leighly}, {Dabbieri}, {Terndrup}, {Gallagher}, \& {Richards}}]{choi2022b}
{Choi}, H., {Leighly}, K.~M., {Dabbieri}, C., {et~al.} 2022{\natexlab{a}}, \bibinfo{title}{{The Physical Properties of Low-redshift FeLoBAL Quasars. III. The Location and Geometry of the Outflows},} \apj, 936, 110, \dodoi{10.3847/1538-4357/ac854c}

\bibitem[{H. {Choi} {et~al.}(2022{\natexlab{b}}){Choi}, {Leighly}, {Terndrup}, {Dabbieri}, {Gallagher}, \& {Richards}}]{choi2022a}
{Choi}, H., {Leighly}, K.~M., {Terndrup}, D.~M., {et~al.} 2022{\natexlab{b}}, \bibinfo{title}{{The Physical Properties of Low-redshift FeLoBAL Quasars. I. Spectral-synthesis Analysis of the Broad Absorption-line (BAL) Outflows Using SimBAL},} \apj, 937, 74, \dodoi{10.3847/1538-4357/ac61d9}

\bibitem[{H. {Choi} {et~al.}(2020){Choi}, {Leighly}, {Terndrup}, {Gallagher}, \& {Richards}}]{choi2020}
{Choi}, H., {Leighly}, K.~M., {Terndrup}, D.~M., {Gallagher}, S.~C., \& {Richards}, G.~T. 2020, \bibinfo{title}{{Discovery of a Remarkably Powerful Broad Absorption-line Quasar Outflow in SDSS J135246.37+423923.5},} \apj, 891, 53, \dodoi{10.3847/1538-4357/ab6f72}

\bibitem[{L. {Coatman} {et~al.}(2017){Coatman}, {Hewett}, {Banerji}, {Richards}, {Hennawi}, \& {Prochaska}}]{coatman2017}
{Coatman}, L., {Hewett}, P.~C., {Banerji}, M., {et~al.} 2017, \bibinfo{title}{{Correcting C IV-based virial black hole masses},} \mnras, 465, 2120, \dodoi{10.1093/mnras/stw2797}

\bibitem[{S.~M. {Crawford} {et~al.}(2010){Crawford}, {Still}, {Schellart}, {Balona}, {Buckley}, {Dugmore}, {Gulbis}, {Kniazev}, {Kotze}, {Loaring}, {Nordsieck}, {Pickering}, {Potter}, {Romero Colmenero}, {Vaisanen}, {Williams}, \& {Zietsman}}]{Crawford2010}
{Crawford}, S.~M., {Still}, M., {Schellart}, P., {et~al.} 2010, in Society of Photo-Optical Instrumentation Engineers (SPIE) Conference Series, Vol. 7737, Observatory Operations: Strategies, Processes, and Systems III, ed. D.~R. {Silva}, A.~B. {Peck}, \& B.~T. {Soifer}, 773725, \dodoi{10.1117/12.857000}

\bibitem[{R. {Dav{\'e}} {et~al.}(2019){Dav{\'e}}, {Angl{\'e}s-Alc{\'a}zar}, {Narayanan}, {Li}, {Rafieferantsoa}, \& {Appleby}}]{dave2019}
{Dav{\'e}}, R., {Angl{\'e}s-Alc{\'a}zar}, D., {Narayanan}, D., {et~al.} 2019, \bibinfo{title}{{SIMBA: Cosmological simulations with black hole growth and feedback},} \mnras, 486, 2827, \dodoi{10.1093/mnras/stz937}

\bibitem[{D. {De Cicco} {et~al.}(2018){De Cicco}, {Brandt}, {Grier}, {Paolillo}, {Filiz Ak}, {Schneider}, \& {Trump}}]{cicco2018}
{De Cicco}, D., {Brandt}, W.~N., {Grier}, C.~J., {et~al.} 2018, \bibinfo{title}{{C IV broad absorption line disappearance in a large SDSS QSO sample},} \aap, 616, A114, \dodoi{10.1051/0004-6361/201732497}

\bibitem[{M. {de Kool} {et~al.}(2002){de Kool}, {Korista}, \& {Arav}}]{dekool2002}
{de Kool}, M., {Korista}, K.~T., \& {Arav}, N. 2002, \bibinfo{title}{{The Effects of Inhomogeneous Absorbers on the Formation of Intrinsic Quasar Absorption Lines},} \apj, 580, 54, \dodoi{10.1086/343107}

\bibitem[{M. {Dehghanian} {et~al.}(2019){Dehghanian}, {Ferland}, {Peterson}, {Kriss}, {Korista}, {Chatzikos}, {Guzm{\'a}n}, {Arav}, {De Rosa}, {Goad}, {Mehdipour}, \& {van Hoof}}]{dehghanian2019}
{Dehghanian}, M., {Ferland}, G.~J., {Peterson}, B.~M., {et~al.} 2019, \bibinfo{title}{{A Wind-based Unification Model for NGC 5548: Spectral Holidays, Nondisk Emission, and Implications for Changing-look Quasars},} \apjl, 882, L30, \dodoi{10.3847/2041-8213/ab3d41}

\bibitem[{S. {Dyda} {et~al.}(2020){Dyda}, {Proga}, \& {Reynolds}}]{dyda2020}
{Dyda}, S., {Proga}, D., \& {Reynolds}, C.~S. 2020, \bibinfo{title}{{Effects of opacity temperature dependence on radiatively accelerated clouds},} \mnras, 493, 437, \dodoi{10.1093/mnras/staa304}

\bibitem[{G.~J. {Ferland} {et~al.}(2017){Ferland}, {Chatzikos}, {Guzm{\'a}n}, {Lykins}, {van Hoof}, {Williams}, {Abel}, {Badnell}, {Keenan}, {Porter}, \& {Stancil}}]{cloudy2017}
{Ferland}, G.~J., {Chatzikos}, M., {Guzm{\'a}n}, F., {et~al.} 2017, \bibinfo{title}{{The 2017 Release Cloudy},} \rmxaa, 53, 385.
\newblock \doarXiv{1705.10877}

\bibitem[{N. {Filiz Ak} {et~al.}(2012){Filiz Ak}, {Brandt}, {Hall}, {Schneider}, {Anderson}, {Gibson}, {Lundgren}, {Myers}, {Petitjean}, {Ross}, {Shen}, {York}, {Bizyaev}, {Brinkmann}, {Malanushenko}, {Oravetz}, {Pan}, {Simmons}, \& {Weaver}}]{filiz2012}
{Filiz Ak}, N., {Brandt}, W.~N., {Hall}, P.~B., {et~al.} 2012, \bibinfo{title}{{Broad Absorption Line Disappearance on Multi-year Timescales in a Large Quasar Sample},} \apj, 757, 114, \dodoi{10.1088/0004-637X/757/2/114}

\bibitem[{N. {Filiz Ak} {et~al.}(2013){Filiz Ak}, {Brandt}, {Hall}, {Schneider}, {Anderson}, {Hamann}, {Lundgren}, {Myers}, {P{\^a}ris}, {Petitjean}, {Ross}, {Shen}, \& {York}}]{Filiz2013}
{Filiz Ak}, N., {Brandt}, W.~N., {Hall}, P.~B., {et~al.} 2013, \bibinfo{title}{{Broad Absorption Line Variability on Multi-year Timescales in a Large Quasar Sample},} \apj, 777, 168, \dodoi{10.1088/0004-637X/777/2/168}

\bibitem[{R.~R. {Gibson} {et~al.}(2008){Gibson}, {Brandt}, {Schneider}, \& {Gallagher}}]{Gibson2008}
{Gibson}, R.~R., {Brandt}, W.~N., {Schneider}, D.~P., \& {Gallagher}, S.~C. 2008, \bibinfo{title}{{Quasar Broad Absorption Line Variability on Multiyear Timescales},} \apj, 675, 985, \dodoi{10.1086/527462}

\bibitem[{R.~R. {Gibson} {et~al.}(2009){Gibson}, {Jiang}, {Brandt}, {Hall}, {Shen}, {Wu}, {Anderson}, {Schneider}, {Vand en Berk}, {Gallagher}, {Fan}, \& {York}}]{gibson2009}
{Gibson}, R.~R., {Jiang}, L., {Brandt}, W.~N., {et~al.} 2009, \bibinfo{title}{{A Catalog of Broad Absorption Line Quasars in Sloan Digital Sky Survey Data Release 5},} \apj, 692, 758, \dodoi{10.1088/0004-637X/692/1/758}

\bibitem[{K.~S. {Green} {et~al.}(2023){Green}, {Gallagher}, {Leighly}, {Choi}, {Grupe}, {Terndrup}, {Richards}, \& {Komossa}}]{green2023}
{Green}, K.~S., {Gallagher}, S.~C., {Leighly}, K.~M., {et~al.} 2023, \bibinfo{title}{{Investigating the Origin of the Absorption-line Variability in the Narrow-line Seyfert 1 Galaxy WPVS 007},} \apj, 953, 186, \dodoi{10.3847/1538-4357/ace2c4}

\bibitem[{F. {Hamann}(1997){Hamann}}]{Hamann1997}
{Hamann}, F. 1997, \bibinfo{title}{{Metal Abundances and Ionization in Quasar Intrinsic Absorbers},} \apjs, 109, 279, \dodoi{10.1086/312980}

\bibitem[{F. {Hamann} {et~al.}(2013){Hamann}, {Chartas}, {McGraw}, {Rodriguez Hidalgo}, {Shields}, {Capellupo}, {Charlton}, \& {Eracleous}}]{hamann2013}
{Hamann}, F., {Chartas}, G., {McGraw}, S., {et~al.} 2013, \bibinfo{title}{{Extreme-velocity quasar outflows and the role of X-ray shielding},} \mnras, 435, 133, \dodoi{10.1093/mnras/stt1231}

\bibitem[{F. {Hamann} {et~al.}(2019){Hamann}, {Herbst}, {Paris}, \& {Capellupo}}]{hamann2019}
{Hamann}, F., {Herbst}, H., {Paris}, I., \& {Capellupo}, D. 2019, \bibinfo{title}{{On the structure and energetics of quasar broad absorption-line outflows},} \mnras, 483, 1808, \dodoi{10.1093/mnras/sty2900}

\bibitem[{P.~C. {Hewett} \& C.~B. {Foltz}(2003){Hewett} \& {Foltz}}]{hewett2003}
{Hewett}, P.~C., \& {Foltz}, C.~B. 2003, \bibinfo{title}{{The Frequency and Radio Properties of Broad Absorption Line Quasars},} \aj, 125, 1784, \dodoi{10.1086/368392}

\bibitem[{P.~C. {Hewett} \& V. {Wild}(2010){Hewett} \& {Wild}}]{Hewett2010}
{Hewett}, P.~C., \& {Wild}, V. 2010, \bibinfo{title}{{Improved redshifts for SDSS quasar spectra},} \mnras, 405, 2302, \dodoi{10.1111/j.1365-2966.2010.16648.x}

\bibitem[{H.~A. {Kobulnicky} {et~al.}(2003){Kobulnicky}, {Nordsieck}, {Burgh}, {Smith}, {Percival}, {Williams}, \& {O'Donoghue}}]{Kobulnicky2003}
{Kobulnicky}, H.~A., {Nordsieck}, K.~H., {Burgh}, E.~B., {et~al.} 2003, in Society of Photo-Optical Instrumentation Engineers (SPIE) Conference Series, Vol. 4841, Instrument Design and Performance for Optical/Infrared Ground-based Telescopes, ed. M.~{Iye} \& A.~F.~M. {Moorwood}, 1634--1644, \dodoi{10.1117/12.460315}

\bibitem[{J. Kormendy \& L.~C. Ho(2013)Kormendy \& Ho}]{kormendy2013}
Kormendy, J., \& Ho, L.~C. 2013, \bibinfo{title}{Coevolution (Or Not) of Supermassive Black Holes and Host Galaxies,} Annual Review of Astronomy and Astrophysics, 51, 511, \dodoi{10.1146/annurev-astro-082708-101811}

\bibitem[{K.~M. {Leighly} {et~al.}(2015){Leighly}, {Cooper}, {Grupe}, {Terndrup}, \& {Komossa}}]{leighly2015}
{Leighly}, K.~M., {Cooper}, E., {Grupe}, D., {Terndrup}, D.~M., \& {Komossa}, S. 2015, \bibinfo{title}{{Variable Reddening and Broad Absorption Lines in the Narrow-line Seyfert 1 Galaxy WPVS 007: An Origin in the Torus},} \apjl, 809, L13, \dodoi{10.1088/2041-8205/809/1/L13}

\bibitem[{K.~M. {Leighly} {et~al.}(2018){Leighly}, {Terndrup}, {Gallagher}, {Richards}, \& {Dietrich}}]{leighly2018}
{Leighly}, K.~M., {Terndrup}, D.~M., {Gallagher}, S.~C., {Richards}, G.~T., \& {Dietrich}, M. 2018, \bibinfo{title}{{The z = 0.54 LoBAL Quasar SDSS J085053.12+445122.5. I. Spectral Synthesis Analysis Reveals a Massive Outflow},} \apj, 866, 7, \dodoi{10.3847/1538-4357/aadee6}

\bibitem[{K.~M. {Leighly} {et~al.}(2019){Leighly}, {Terndrup}, {Lucy}, {Choi}, {Gallagher}, {Richards}, {Dietrich}, \& {Raney}}]{leighly2019}
{Leighly}, K.~M., {Terndrup}, D.~M., {Lucy}, A.~B., {et~al.} 2019, \bibinfo{title}{{The z = 0.54 LoBAL Quasar SDSS J085053.12+445122.5. II. The Nature of Partial Covering in the Broad-absorption-line Outflow},} \apj, 879, 27, \dodoi{10.3847/1538-4357/ab212a}

\bibitem[{F.~J. {Masci} {et~al.}(2019){Masci}, {Laher}, {Rusholme}, {Shupe}, {Groom}, {Surace}, {Jackson}, {Monkewitz}, {Beck}, {Flynn}, {Terek}, {Landry}, {Hacopians}, {Desai}, {Howell}, {Brooke}, {Imel}, {Wachter}, {Ye}, {Lin}, {Cenko}, {Cunningham}, {Rebbapragada}, {Bue}, {Miller}, {Mahabal}, {Bellm}, {Patterson}, {Juri{\'c}}, {Golkhou}, {Ofek}, {Walters}, {Graham}, {Kasliwal}, {Dekany}, {Kupfer}, {Burdge}, {Cannella}, {Barlow}, {Van Sistine}, {Giomi}, {Fremling}, {Blagorodnova}, {Levitan}, {Riddle}, {Smith}, {Helou}, {Prince}, \& {Kulkarni}}]{ztf_ref}
{Masci}, F.~J., {Laher}, R.~R., {Rusholme}, B., {et~al.} 2019, \bibinfo{title}{{The Zwicky Transient Facility: Data Processing, Products, and Archive},} \pasp, 131, 018003, \dodoi{10.1088/1538-3873/aae8ac}

\bibitem[{S.~M. {McGraw} {et~al.}(2017){McGraw}, {Brandt}, {Grier}, {Filiz Ak}, {Hall}, {Schneider}, {Anderson}, {Green}, {Hutchinson}, {Macleod}, \& {Vivek}}]{mcgraw2017}
{McGraw}, S.~M., {Brandt}, W.~N., {Grier}, C.~J., {et~al.} 2017, \bibinfo{title}{{Broad absorption line disappearance and emergence using multiple-epoch spectroscopy from the Sloan Digital Sky Survey},} \mnras, 469, 3163, \dodoi{10.1093/mnras/stx1063}

\bibitem[{S. {Muzahid} {et~al.}(2016){Muzahid}, {Srianand}, {Charlton}, \& {Eracleous}}]{Muzahid2016}
{Muzahid}, S., {Srianand}, R., {Charlton}, J., \& {Eracleous}, M. 2016, \bibinfo{title}{{On the covering fraction variability in an EUV mini-BAL outflow from PG 1206+459},} \mnras, 457, 2665, \dodoi{10.1093/mnras/stw132}

\bibitem[{J.~P. {Ostriker} {et~al.}(2010){Ostriker}, {Choi}, {Ciotti}, {Novak}, \& {Proga}}]{ostriker2010}
{Ostriker}, J.~P., {Choi}, E., {Ciotti}, L., {Novak}, G.~S., \& {Proga}, D. 2010, \bibinfo{title}{{Momentum Driving: Which Physical Processes Dominate Active Galactic Nucleus Feedback?},} \apj, 722, 642, \dodoi{10.1088/0004-637X/722/1/642}

\bibitem[{I. {P{\^a}ris} {et~al.}(2012){P{\^a}ris}, {Petitjean}, {Aubourg}, {Bailey}, {Ross}, {Myers}, {Strauss}, {Anderson}, {Arnau}, {Bautista}, {Bizyaev}, {Bolton}, {Bovy}, {Brandt}, {Brewington}, {Browstein}, {Busca}, {Capellupo}, {Carithers}, {Croft}, {Dawson}, {Delubac}, {Ebelke}, {Eisenstein}, {Engelke}, {Fan}, {Filiz Ak}, {Finley}, {Font-Ribera}, {Ge}, {Gibson}, {Hall}, {Hamann}, {Hennawi}, {Ho}, {Hogg}, {Ivezi{\'c}}, {Jiang}, {Kimball}, {Kirkby}, {Kirkpatrick}, {Lee}, {Le Goff}, {Lundgren}, {MacLeod}, {Malanushenko}, {Malanushenko}, {Maraston}, {McGreer}, {McMahon}, {Miralda-Escud{\'e}}, {Muna}, {Noterdaeme}, {Oravetz}, {Palanque-Delabrouille}, {Pan}, {Perez-Fournon}, {Pieri}, {Richards}, {Rollinde}, {Sheldon}, {Schlegel}, {Schneider}, {Slosar}, {Shelden}, {Shen}, {Simmons}, {Snedden}, {Suzuki}, {Tinker}, {Viel}, {Weaver}, {Weinberg}, {White}, {Wood-Vasey}, \& {Y{\`e}che}}]{paris2012}
{P{\^a}ris}, I., {Petitjean}, P., {Aubourg}, {\'E}., {et~al.} 2012, \bibinfo{title}{{The Sloan Digital Sky Survey quasar catalog: ninth data release},} \aap, 548, A66, \dodoi{10.1051/0004-6361/201220142}

\bibitem[{J.~W. {Petley} {et~al.}(2022){Petley}, {Morabito}, {Alexander}, {Rankine}, {Fawcett}, {Rosario}, {Matthews}, {Shimwell}, \& {Drabent}}]{petley2022}
{Petley}, J.~W., {Morabito}, L.~K., {Alexander}, D.~M., {et~al.} 2022, \bibinfo{title}{{Connecting radio emission to AGN wind properties with broad absorption line quasars},} \mnras, 515, 5159, \dodoi{10.1093/mnras/stac2067}

\bibitem[{J.~W. {Petley} {et~al.}(2024){Petley}, {Morabito}, {Rankine}, {Richards}, {Thomas}, {Alexander}, {Fawcett}, {Calistro Rivera}, {Prandoni}, {Best}, \& {Kolwa}}]{petley2024}
{Petley}, J.~W., {Morabito}, L.~K., {Rankine}, A.~L., {et~al.} 2024, \bibinfo{title}{{How does the radio enhancement of broad absorption line quasars relate to colour and accretion rate?},} \mnras, 529, 1995, \dodoi{10.1093/mnras/stae626}

\bibitem[{D. {Proga} \& T. {Waters}(2015){Proga} \& {Waters}}]{proga2015}
{Proga}, D., \& {Waters}, T. 2015, \bibinfo{title}{{Cloud Formation and Acceleration in a Radiative Environment},} \apj, 804, 137, \dodoi{10.1088/0004-637X/804/2/137}

\bibitem[{T.~A. {Reichard} {et~al.}(2003){Reichard}, {Richards}, {Hall}, {Schneider}, {Vanden Berk}, {Fan}, {York}, {Knapp}, \& {Brinkmann}}]{Reichard2003}
{Reichard}, T.~A., {Richards}, G.~T., {Hall}, P.~B., {et~al.} 2003, \bibinfo{title}{{Continuum and Emission-Line Properties of Broad Absorption Line Quasars},} \aj, 126, 2594, \dodoi{10.1086/379293}

\bibitem[{G.~T. {Richards} {et~al.}(2006){Richards}, {Lacy}, {Storrie-Lombardi}, {Hall}, {Gallagher}, {Hines}, {Fan}, {Papovich}, {Vanden Berk}, {Trammell}, {Schneider}, {Vestergaard}, {York}, {Jester}, {Anderson}, {Budav{\'a}ri}, \& {Szalay}}]{richards2006}
{Richards}, G.~T., {Lacy}, M., {Storrie-Lombardi}, L.~J., {et~al.} 2006, \bibinfo{title}{{Spectral Energy Distributions and Multiwavelength Selection of Type 1 Quasars},} \apjs, 166, 470, \dodoi{10.1086/506525}

\bibitem[{P. {Rodr{\'\i}guez Hidalgo} {et~al.}(2025){Rodr{\'\i}guez Hidalgo}, {Choi}, {Hall}, {Leighly}, {Flores}, {Charles}, {DeFrancesco}, {Hlavacek-Larrondo}, \& {Perreault-Levasseur}}]{paola2025}
{Rodr{\'\i}guez Hidalgo}, P., {Choi}, H., {Hall}, P.~B., {et~al.} 2025, \bibinfo{title}{{Massive Extremely High-velocity Outflow in the Quasar J164653.72+243942.2},} \apj, 990, 152, \dodoi{10.3847/1538-4357/adef0d}

\bibitem[{J.~A. {Rogerson} {et~al.}(2018){Rogerson}, {Hall}, {Ahmed}, {Rodr{\'\i}guez Hidalgo}, {Brandt}, \& {Filiz Ak}}]{rogerson2018}
{Rogerson}, J.~A., {Hall}, P.~B., {Ahmed}, N.~S., {et~al.} 2018, \bibinfo{title}{{Emergence and Variability of Broad Absorption Line Quasar Outflows},} \apj, 862, 22, \dodoi{10.3847/1538-4357/aabfe5}

\bibitem[{M.~J. {Temple} {et~al.}(2024){Temple}, {Rankine}, {Banerji}, {Hennawi}, {Hewett}, {Matthews}, {Nanni}, {Ricci}, \& {Richards}}]{temple2024}
{Temple}, M.~J., {Rankine}, A.~L., {Banerji}, M., {et~al.} 2024, \bibinfo{title}{{[O III] emission in z {\ensuremath{\approx}} 2 quasars with and without broad absorption lines},} \mnras, 532, 424, \dodoi{10.1093/mnras/stae1524}

\bibitem[{J.~R. {Trump} {et~al.}(2006){Trump}, {Hall}, {Reichard}, {Richards}, {Schneider}, {Vanden Berk}, {Knapp}, {Anderson}, {Fan}, {Brinkman}, {Kleinman}, \& {Nitta}}]{trump2006}
{Trump}, J.~R., {Hall}, P.~B., {Reichard}, T.~A., {et~al.} 2006, \bibinfo{title}{{A Catalog of Broad Absorption Line Quasars from the Sloan Digital Sky Survey Third Data Release},} \apjs, 165, 1, \dodoi{10.1086/503834}

\bibitem[{M. {Vivek} {et~al.}(2026){Vivek}, {Aromal}, {Srianand}, {Anjali}, {Gallagher}, \& {Rachana}}]{vivek2026}
{Vivek}, M., {Aromal}, P., {Srianand}, R., {et~al.} 2026, \bibinfo{title}{{Recurrent Multiyear Mg II Broad Absorption Line Variability in SDSS J1333+0012},} \apj, 1007, 113, \dodoi{10.3847/1538-4357/ae8aec}

\bibitem[{M. {Vivek} {et~al.}(2018){Vivek}, {Srianand}, \& {Dawson}}]{vivek2018}
{Vivek}, M., {Srianand}, R., \& {Dawson}, K.~S. 2018, \bibinfo{title}{{Rapidly varying Mg II broad absorption line in SDSS J133356.02 + 001229.1},} \mnras, 481, 5570, \dodoi{10.1093/mnras/sty2712}

\bibitem[{M. {Vivek} {et~al.}(2014){Vivek}, {Srianand}, {Petitjean}, {Mohan}, {Mahabal}, \& {Samui}}]{Vivek2014}
{Vivek}, M., {Srianand}, R., {Petitjean}, P., {et~al.} 2014, \bibinfo{title}{{Variability in Low Ionization Broad Absorption Line outflows},} \mnras, 440, 799, \dodoi{10.1093/mnras/stu288}

\bibitem[{T. {Wang} {et~al.}(2015){Wang}, {Yang}, {Wang}, \& {Ferland}}]{wang2015}
{Wang}, T., {Yang}, C., {Wang}, H., \& {Ferland}, G. 2015, \bibinfo{title}{{Evidence for Photoionization-driven Broad Absorption Line Variability},} \apj, 814, 150, \dodoi{10.1088/0004-637X/814/2/150}

\bibitem[{R.~J. {Weymann} {et~al.}(1991){Weymann}, {Morris}, {Foltz}, \& {Hewett}}]{Weymann1991}
{Weymann}, R.~J., {Morris}, S.~L., {Foltz}, C.~B., \& {Hewett}, P.~C. 1991, \bibinfo{title}{{Comparisons of the Emission-Line and Continuum Properties of Broad Absorption Line and Normal Quasi-stellar Objects},} \apj, 373, 23, \dodoi{10.1086/170020}

\bibitem[{R. {Wheatley} {et~al.}(2024){Wheatley}, {Grier}, {Hall}, {Brandt}, {Lotz}, {Schneider}, {Trump}, {Shen}, {Seaton}, {Anderson}, {Temple}, {Assef}, {Fries}, {Homayouni}, {Kakkad}, {Koekemoer}, {Mart{\'\i}nez-Aldama}, {Negrete}, {Ricci}, {Bizyaev}, {Brownstein}, {Morrison}, \& {Pan}}]{wheatley2024}
{Wheatley}, R., {Grier}, C.~J., {Hall}, P.~B., {et~al.} 2024, \bibinfo{title}{{The SDSS-V Black Hole Mapper Reverberation Mapping Project: C IV Broad Absorption Line Acceleration in the Quasar SBS 1408+544},} \apj, 968, 49, \dodoi{10.3847/1538-4357/ad429e}

\bibitem[{W. {Yi} {et~al.}(2019b){Yi}, {Brandt}, {Hall}, {Vivek}, {Grier}, {Filiz Ak}, {Schneider}, \& {McGraw}}]{yi2019b}
{Yi}, W., {Brandt}, W.~N., {Hall}, P.~B., {et~al.} 2019b, \bibinfo{title}{{Variability of Low-ionization Broad Absorption-line Quasars Based on Multi-epoch Spectra from the Sloan Digital Sky Survey},} \apjs, 242, 28, \dodoi{10.3847/1538-4365/ab1f90}

\bibitem[{W. {Yi} {et~al.}(2024){Yi}, {Hall}, {Yuan}, {Brandt}, {Schneider}, {He}, {Bai}, \& {Wu}}]{yi2024}
{Yi}, W., {Hall}, P.~B., {Yuan}, Z., {et~al.} 2024, \bibinfo{title}{{Quasar Winds Caught on Acceleration and Deceleration},} \apjs, 271, 61, \dodoi{10.3847/1538-4365/ad2a42}

\bibitem[{W. {Yi} {et~al.}(2026){Yi}, {Rodr{\'\i}guez Hidalgo}, {Chen}, {Hall}, {He}, {Easton}, {Schneider}, {Brandt}, {Wu}, {Lu}, {Wang}, \& {Feng}}]{yi2026}
{Yi}, W., {Rodr{\'\i}guez Hidalgo}, P., {Chen}, C., {et~al.} 2026, \bibinfo{title}{{Radial Gradients Revealed by Multiscale Outflows from Down-the-barrel Spectroscopy toward a Quasar at Redshift 3.4},} \apj, 1006, 216, \dodoi{10.3847/1538-4357/ae8022}

\end{thebibliography}
\bibliographystyle{aasjournalv7}

\end{document}